\documentclass[aps,twocolumn]{revtex4}
\usepackage{epsfig}
\usepackage{graphicx}
\usepackage{amsmath,amssymb,amsfonts, bm}
\usepackage{array}
\usepackage{url}
\usepackage{multirow}
\usepackage{float}
\usepackage{lineno}
\usepackage{xspace}
\usepackage{ulem}
\usepackage[usenames,dvipsnames]{color}
\usepackage{epstopdf}
\usepackage{braket}
\usepackage{hyperref}
\usepackage{orcidlink}
\begin{document}
\title{Double Photoionization of the He Isoelectronic Sequence: Effects of Different Correlated Final State Wave Functions on the Five-Fold Differential Cross Section}
\author{Ujjwal Jyoti Nath\,\orcidlink{0009-0002-7842-5546}}
\email{p20230470@pilani.bits-pilani.ac.in}
\author{Rakesh Choubisa\,\orcidlink{0000-0003-3000-6174}}
\email{rchoubisa@pilani.bits-pilani.ac.in}
\affiliation{Department of Physics, Birla Institute of Technology and Science-Pilani, Pilani Campus, Rajasthan, 333031, India.}

\begin{abstract}
We calculate the five-fold differential cross sections (FDCS) for double photoionization (DPI) of the He isoelectronic sequence, $\mathrm{H}^{-}$, $\mathrm{He}$, $\mathrm{Li}^{+}$, and $\mathrm{Be}^{2+}$ in a coplanar geometry using linearly polarized light in the first-order perturbation theory in the length gauge, employing a common Le-Sech wave function to describe the initial ground state of the targets. We perform a comparative analysis using the Brauner-Briggs-Klar (BBK) wave function, the Two-Coulomb wave with a Gamow factor (2CG), and the Dynamically Screened Three-Coulomb (DS3C) wave function. The emission angle of one of the ejected electrons is kept fixed with respect to the polarization axis and compute the FDCSs as a function of the emission angle of the other electron for different energy sharing conditions between them. For He, we consider excess energies of 20 eV and 40 eV above double ionization threshold for equal energy sharing, while an excess energy of 20 eV is considered for $\mathrm{Li}^{+}$ and $\mathrm{Be}^{2+}$, and 10 eV for $\mathrm{H}^{-}$ ion. We explicitly analyze an asymmetric energy sharing case in which the fast and slow photoelectrons carry 85\% and 15\% of the total available excess energy of 10 eV for $\mathrm{H}^{-}$ ion and 20 eV for the other targets, respectively. The FDCS distributions obtained using these three wave functions with the experimental data for He, as well as among themselves for the other targets, reveals that the BBK wave function provides the most reliable description of the DPI processes in length gauge. The peak positions, angular shapes, and magnitudes of the FDCS distributions show a clear dependence on the choice of final state wave function and the nuclear charge $Z$. These results highlight the crucial role of an accurate treatment of the three-body continuum wave function in describing the DPI of two-electron systems.

\end{abstract}
\maketitle
\section{Introduction}
Double photoionization (DPI) is one of the most fundamental correlated few-body problems in atomic collision physics, governed simultaneously by the electron-photon interaction and strong electron-electron correlation, especially in the final double-continuum state \cite{PhysRevLett.67.3764, J_S_Briggs_2000,byron1967multiple}. In this context, correlation refers to the interdependent motion of the two emitted electrons, particularly how they share the available energy, momentum, and angular momentum while escaping from the influence of the atomic nucleus. DPI involves the simultaneous response of both electrons and is therefore strongly influenced by their mutual Coulomb repulsion and their interaction with the residual ion. Consequently, an accurate theoretical description of the DPI processes requires a proper treatment of both the interaction of the outgoing electrons with the residual ion and their mutual Coulomb repulsion.

Several theoretical investigations are reported on the DPI of two-electron systems using the convergent close-coupling (CCC) formalism \cite{Anatoli_S_Kheifets_1998, PhysRevA.62.065402}, convergent close-coupling (CCC) formalism along with three-Coulomb wave final state \cite{bolognesi2001complementary}, time-dependent convergent close-coupling (CCC) formalism \cite{ J_Colgan_2001, foster2006charge}, exterior complex scaling method \cite{PhysRevA.75.042715, PhysRevA.69.032707}, basis set method \cite{PhysRevA.51.R2676}, considering suitable analytical wave functions \cite{chakrabarti2005comparison, PhysRevA.67.064701, PhysRevA.71.034703} from near-threshold to higher energies.

As the most complete observable of the DPI processes, the five-fold differential cross section (FDCS) encapsulates all essential kinematic information, fully resolving the energy sharing and emission angles of both outgoing photoelectrons. The FDCS was first calculated by Mazeau \textit{et al.} for the DPI of Kr in 1991 \cite{PhysRevLett.67.820}. For the simplest two-electron system, namely He, the FDCS was first calculated by Schwarzkopf \textit{et al.} in 1993 \cite{PhysRevLett.70.3008}. Some experimental measurements are also found in the literature at different energies above threshold \cite{PhysRevLett.85.530,achler2001photo, dawson2001helium, PhysRevLett.74.2192, PhysRevA.65.034702,brauning1998absolute,  PhysRevLett.89.033004}. 

In DPI processes, absorption of a single photon leads to the emission of two continuum electrons, making the process highly sensitive to the choice of the final state wave function \cite{PhysRevA.48.R1733}. The independent particle model is inadequate to predict the correct angular distribution of these events, as the fundamental electron-electron correlation is not taken into account \cite{PhysRevA.81.063419}. So, a better final state continuum wave function is required to accurately capture the ionization dynamics. Brauner, Briggs, and Klar developed a correlated wave function that incorporates the three-body Coulomb interaction in the asymptotic region \cite{brauner1989triply}. Commonly referred to as the BBK wave function, which satisfies the proper asymptotic boundary conditions for double ionization, this formulation has subsequently been employed by Maulbetsch and Briggs to investigate the angular distributions of the photoelectrons produced in the DPI of He \cite{maulbetsch1993angular, maulbetsch1993angular2, maulbetsch1994double}. The BBK wave function employs the standard Sommerfeld parameters for the three pairwise Coulomb interactions. The dynamically screened three-Coulomb wave function (DS3C) proposed by Berakdar and Briggs in 1994 \cite{PhysRevLett.72.3799}, on the other hand introduces dynamically modified Sommerfeld parameters. There is an approximate form of the BBK wave function, known as the A3C model, consisting of two-Coulomb waves with a repulsive Gamow factor (2CG) \cite{hda1994angular, PhysRevA.51.3735}. This factor acts as the normalization constant for the two-body Coulomb wave function, rigorously describing the mutual interaction between the two continuum electrons in the final state and incorporating the final state correlation.

Previous theoretical investigations of He and other atomic targets show that the differential cross sections can be sensitive to the choice of initial and final state wave functions, and therefore systematic studies of the helium isoelectronic sequence provide a useful means of examining the dependence of correlation effects on nuclear charge $Z$. To the best of our knowledge, no detailed comparison of different correlated continuum wave functions for the FDCSs across the helium isoelectronic sequence, using a common initial state has been reported previously, and the present work addresses this gap. Here, we perform a comprehensive investigation of the FDCSs for single-photon DPI of $\mathrm{H}^{-}$, $\mathrm{He}$, $\mathrm{Li}^{+}$, and $\mathrm{Be}^{2+}$, with atomic numbers $Z = 1,2,3$ and $4$, respectively. We employ a common Le-Sech form of initial state wave function \cite{le1997accurate} for all the targets, while three different correlated continuum wave functions, BBK, 2CG, and DS3C, are used to describe the final state. The photon-target interaction is considered in the length gauge, within the framework of first-order perturbative approach using linearly polarized light. By keeping the same gauge and initial state, the influence of the final state correlation can be examined more directly. The calculations are carried out for both equal and unequal energy-sharing conditions, with particular attention to highly asymmetric energy sharing. The results obtained with the three wave functions are compared with one another to determine how sensitive the FDCSs are to the description of the final state. In addition, we examine how the FDCSs evolve with increasing nuclear charge, from the weakly bound $\mathrm{H}^{-}$ to the more tightly bound $\mathrm{Be}^{2+}$. Since experimental data are available only for $\mathrm{He}$, the three theoretical results are compared with it for this target alone, which allows the final state description that best reproduces the experimental FDCSs to be identified. For the remaining targets, this wave function is adopted as the benchmark against which the other two are scaled.

This paper is structured as follows. In the next section, we describe the theoretical formalism of the DPI processes. In Section~\ref{sec3}, we present our results and discussion, followed by a summary in Section~\ref{sec4}. Atomic units (a.u.) ($\hbar = 4\pi\varepsilon_0 = e = m_e = 1$ and $c = 1/\alpha$, where $\alpha$ is the fine-structure constant) are used throughout the paper, unless otherwise stated.

	
\section{Theory}
\label{sec2}
Semi-classical treatments have emerged as a reliable and widely accepted framework for
describing light-matter interaction. While fully quantum mechanical approaches treat both matter and electromagnetic radiation quantum mechanically, in the semiclassical approaches, targets are described quantum mechanically, while the electromagnetic field is treated classically. As weak electromagnetic waves can also possess a large photon occupancy, the photon number can then be treated as a continuously varying quantity and Maxwell’s equations can be applied to the electromagnetic wave. It should be noted that even though single-photon DPI refers to a single-photon absorption event, it does not necessarily follow that an incident beam comprises one photon. Moreover, there is no spontaneous emission involved in the DPI processes, hence quantization of the electromagnetic field is not required. Therefore, the single-photon DPI can be investigated within the semiclassical framework \cite{bransden2003physics}.

The DPI processes of any target  $A$ are represented as
\begin{equation}
    \gamma + A = A^{2+} + e^{-} + e^{-}
\end{equation}
Here $\gamma$ and $e^{-}$'s denote the incoming photon and the two ejected electrons, respectively.
The unperturbed Hamiltonian of the two-electron system is given as 
\begin{equation}
H_0 = \frac{{\hat{p}}_1^2}{2} + \frac{{\hat{p}}_2^2}{2} - \frac{Z}{\mathbf{r}_1} - \frac{Z}{\mathbf{r}_2} + \frac{1}{|\mathbf{r}_1 - \mathbf{r}_2|}
\end{equation}

\begin{figure}[t]
\centering
\includegraphics[width=0.48\textwidth]{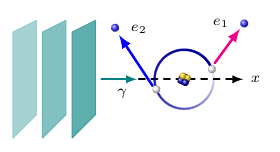}
\caption{Schematic representation of the double photoionization (DPI) of He by an incident plane wave photon, $\gamma$. The small blue spheres correspond to the two ejected photoelectrons $e_1$ and $e_2$, and the white spheres denote the vacancies after their ejection simultaneously.}
\label{fig1}
\end{figure}
Here, $\hat{p}_j$'s ($j = 1,2$) are the canonical momentum operators for the two electrons and $\mathbf{r}_j$'s denote the electron coordinates relative to the nucleus, which is assumed to be fixed at the origin of our coordinate system. The time dependence of the vector potential $\mathbf{A}(\mathbf{r},t)$ can be separated as $e^{-i\omega t}$, while the spatial part $\mathbf{A}(\mathbf{r})$ is retained in the interaction Hamiltonian. The time-dependent factor gives rise to the energy-conservation condition $E_f = E_i + \omega$, for single photon absorption, where $E_i$ and $E_f$ are the energies of the initial bound state and the final double-continuum state, respectively, and $\omega$ is the photon frequency or equivalently, the energy in a.u. Neglecting higher-order terms in $\mathbf{A}(\mathbf{r})$, the interaction Hamiltonian can be expressed as 
\begin{equation}
H_{\mathrm{int}} = \sum_{j=1}^{2} \mathbf{A}(\mathbf{r}_j)\cdot\mathbf{p}_j
\end{equation}
The vector potential associated with the incident photon is expressed as
\begin{equation}
    \mathbf{A}(\mathbf{r}_j) = \hat{\boldsymbol{\epsilon}}e^{i\mathbf{k}\cdot\mathbf{r}_j} 
\end{equation}
where $\hat{\boldsymbol{\epsilon}}$ and $\mathbf{k}$ denote the unit polarization vector and momentum of the incident photon, respectively. In the length gauge, the corresponding transition operator is given by
\begin{equation}
    \hat{O} = \mathbf{A}(\mathbf{r}_j)\cdot(\mathbf{r}_{1}+\mathbf{r}_2).
\end{equation}
The transition matrix element is then defined as
\begin{equation}
\label{eq6}
M_{fi}(\mathbf{k}_1,\mathbf{k}_2) =
\bra{\psi_f(\mathbf{k}_1,\mathbf{k}_2,\mathbf{r}_1,\mathbf{r}_2)}
\hat{O}
\ket{\psi_i(\mathbf{r}_1,\mathbf{r}_2)},
\end{equation}
where $\psi_i(\mathbf{r}_1,\mathbf{r}_2)$ and
$\psi_f(\mathbf{k}_1,\mathbf{k}_2,\mathbf{r}_1,\mathbf{r}_2)$
denote the initial ground state and the double-continuum final state, respectively. The five-fold differential cross section (FDCS), which provides the most detailed description of the DPI processes can then be written as 
\begin{equation}
\label{eq7}
\frac{d^{5}\sigma^{2+}}
{d\theta_{1}\,d\phi_{1}\,d\theta_{2}\,d\phi_{2}\,dE_{1}}
=
4\pi^2\alpha E_\gamma k_1 k_2
\left|M_{fi}(\mathbf{k}_1,\mathbf{k}_2)\right|^{2}.
\end{equation}
which gives the probability that, after absorption of a photon of energy $E_\gamma$, the two emitted electrons emerge with momenta ${k}_1 = \left| \mathbf{k}_1 \right|$ and ${k}_2 = \left| \mathbf{k}_2 \right|$ within the solid angles $d\Omega_1(\theta_{1},\phi_{1})$ and $d\Omega_2(\theta_{2},\phi_{2})$ respectively, while one electron possesses energy within the interval $dE_1$.

\begin{figure}
\centering
\includegraphics[width=0.48\textwidth]{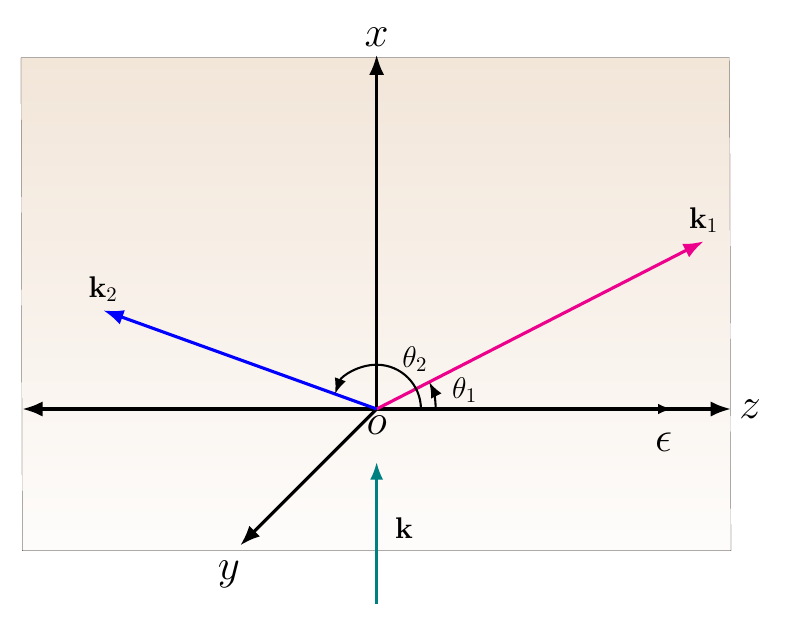}
\caption{Kinematics of the $xz$ coplanar geometry for DPI processes. The two ejected electrons are detected within the solid angles ($\theta_1$,$\phi_1$) and ($\theta_2$, $\phi_2$) with momenta $k_1 = \lvert \mathbf{k}_1\rvert$ and $k_2 = \lvert \mathbf{k}_2 \rvert$ respectively. The incident photon travels along the $x$ axis with momentum $\mathbf{k}$, and the polarization direction is taken along the $z$ axis, with respect to which all angles are measured.}
\label{figxz}
\end{figure}
\subsection{Initial wave function}
The Le-Sech wave function is a standard form of ground state wave function for two-electron systems, which has the form \cite{le1997accurate}
\begin{equation}
\label{eq8}
\begin{split}
\psi_i(\mathbf{r}_1,\mathbf{r}_2)
&= N e^{-Z r_1} e^{-Z r_2}
   \bigl[\cosh(\lambda r_1)+\cosh(\lambda r_2)\bigr] 
   \\  &\hspace{2.1cm}\times \bigl[1+0.5\, r_{12} e^{-a r_{12}}\bigr]
\end{split}
\end{equation}
N is the normalization constant, which can be found in terms of $Z$.
\begin{table}[htbp]
\centering
\caption{Optimized values of the parameters $\lambda$ and $a$ along with the ground-state energies of H$^{-}$, He, Li$^{+}$ and Be$^{2+}$ \cite{le1997accurate}}
\vskip 0.25cm
\begin{tabular*}{\columnwidth}{@{\extracolsep{\fill}}lcccc@{}}
\hline\hline
\noalign{\vspace{3pt}} 
Atom & $\lambda$ & $a$ & Energy (a.u.) & Accurate energy (a.u.) \\
\hline 

H$^{-}$   & 0.52 & 0.00 & $-0.5252$  & $-0.5277$ \\
He        & 0.7  & 0.17 & $-2.9020$  & $-2.9037$ \\
Li$^{+}$  & 0.84 & 0.36 & $-7.2781$  & $-7.2799$ \\
Be$^{2+}$ & 0.9  & 0.45 & $-13.6535$ & $-13.6555$ \\
\hline\hline
\label{table1}
\end{tabular*}
\end{table}
The parameters $\lambda$ and $a$ for different targets are given in Table \ref{table1}. Previous studies have shown that the angular structure is predominantly governed by correlated final-state continuum dynamics, while initial-state correlation produces only comparatively modest effects \cite{maulbetsch1993angular}, at least for the atomic targets \cite{bello2019role}. So, for computational efficiency, it's justified to use the truncated form of Eq.~\eqref{eq15} \cite{choubisa2003coplanar, dhankhar2020double}.
\begin{equation}
\label{eq9}
\begin{split}
\psi_i(\mathbf{r}_1,\mathbf{r}_2)
&= N e^{-Zr_1} e^{-Z r_2}
\bigl[\cosh(\lambda r_1)+\cosh(\lambda r_2)\bigr]
\end{split}
\end{equation}

\subsection{Final wave functions}
In the independent-particle model, the final wave function is given as a product of two independent one-electron Coulomb waves
\begin{equation}
\label{eq10}
\psi_{2c}
= \Phi_{\mathbf{k}_1}(Z_1,\mathbf{r}_1)\Phi_{\mathbf{k}_2}(Z_2,\mathbf{r}_2)
\end{equation}
which is an uncorrelated continuum wave function, where $\Phi_{\mathbf{k}_j}(Z_j,\mathbf{r}_j)$ is the Coulomb wave function for the \(j\)-th electron, escaping with momentum $\mathbf{k}_j$. The Coulomb wave function has the form 
\begin{equation}
\Phi_{\mathbf{k}_j}(Z_j,\mathbf{r}_j) = C_1 e^{i\mathbf{k}_j\cdot\mathbf{r}_j}{}_1F_1\left[
i\alpha_j,1,
-i(k_jr_j+\mathbf{k}_j\cdot\mathbf{r}_j)
\right]
\end{equation}
where, $C_1 = (2\pi)^{-\frac{3}{2}}\Gamma(1-i\alpha_j)e^{-\pi\alpha_j/2}$ with the Sommerfeld parameters, $\alpha_j = -\frac{Z}{k_j}$, $j=1,2$. Here, $\Gamma(1-\alpha_j)$ is the gamma function and ${}_1F_1\left[
i\alpha_j,1,
-i(k_jr_j+\mathbf{k}_j\cdot\mathbf{r}_j)
\right]$ is the confluent hypergeometric function. This wave function is inadequate to account for the correlation between the two ejected electrons. To overcome this, the three-body BBK wave function, $\psi_{BBK}$ is used; which has the form given as \cite{brauner1989triply}
\begin{equation}
\label{eq12}
\begin{aligned}
\psi_{BBK}
={}& \psi_{2c}\, e^{-\pi\alpha_{12}/2}\,
\Gamma(1-i\alpha_{12}) \\
&\times
{}_1F_1\!\left[
i\alpha_{12},\,1,\,
-i\bigl(k_{12}r_{12}
+\mathbf{k}_{12}\cdot\mathbf{r}_{12}\bigr)
\right]
\end{aligned}
\end{equation}
with $\alpha_{12} = \frac{1}{2k_{12}}$ and $k_{12} = \left|{\mathbf{k}_{12}}\right|$.
The electron-electron correlations are incorporated in the inter-electronic distance, $\mathbf{r}_{12} =\mathbf{|r_1-r_2|}$  and its conjugate momentum, $\mathbf{k}_{12} = \frac{\mathbf{k}_1 - \mathbf{k}_2}{2}$.
Eq.~\eqref{eq12} can be reduced to Eq.~\eqref{eq10} simply by removing the correlation terms. The dynamically screened 3C (DS3C) wave, on the other hand, uses the modified Sommerfeld parameters \cite{PhysRevA.56.R2514}, the generalized form of which is as follows
\begin{equation}
\left.
\begin{aligned}
\beta_j &=
-\frac{
Z-\dfrac{k_j}{4k_{12}}
\left(\sin^2\theta\right)D
}{k_j}
\\[8pt]
\beta_{12} &=
\frac{
1-\left(\sin^2\theta\right)D
}{2k_{12}}
\end{aligned}
\right\}
\end{equation}
where $D(\mathbf{k}_1,\mathbf{k}_2, \mathbf{k}_{12}) = 1-\dfrac{\left|k_1-k_2\right|}{4k_{12}}$ and $\theta = 0.5\cos^{-1}\left(\hat{\mathbf{k}}_1\cdot\hat{\mathbf{k}}_2\right)$. These new Sommerfeld parameters satisfy the Peterkop condition \cite{peterkops1977theory}
\begin{equation}
\alpha_1 + \alpha_2 + \alpha_{12} =  \beta_1 + \beta_2 + \beta_{12}
\end{equation}
which ensures the correct asymptotic behavior of the DS3C wave function even after modification. For equal energy sharing of the two ejected electrons, $k_1 = k_2$ and hence, $D(\mathbf{k}_1,\mathbf{k}_2, \mathbf{k}_{12}) = 1$.

Instead of the third Coulomb wave in the three-body wave function representation, the Gamow factor might be another choice with a two-Coulomb wave function (2CG approach) for the double-continuum state. Use of this wave function simplifies the computation without introducing any explicit $r_{12}$ term and makes this wave function suitable for the analytical derivation of the transition matrix elements. This 2CG wave function has the following form \cite{hda1994angular, PhysRevA.51.3735}
\begin{equation}
\label{eq15}
\begin{aligned}
\psi_{2CG}(\mathbf{k}_1,\mathbf{k}_2,\mathbf{r}_1,\mathbf{r}_2)
={}& \frac{C}{\sqrt{2}}\bigl[
   \Phi_{\mathbf{k}_1}(Z_1,\mathbf{r}_1)\,
   \Phi_{\mathbf{k}_2}(Z_2,\mathbf{r}_2)  \\
&\hspace{0.01cm}
   + \Phi_{\mathbf{k}_2}(Z_2,\mathbf{r}_1)\,
   \Phi_{\mathbf{k}_1}(Z_1,\mathbf{r}_2)
\bigr]
\end{aligned}
\end{equation}
where $C$ is the repulsive Gamow factor given by 
\begin{equation} \label{eq14}
C = e^{-\frac{\pi}{4k_{12}}}\,\Gamma\!\left(1-\frac{i}{2k_{12}}\right)
\end{equation}
Several studies have previously used this approach for electron- and positron-impact double ionization of atomic as well as molecular targets\cite{mansouri2004double, lamy2016second, dal2011second, chuluunbaatar2012correlated}. We use the above mentioned final state double-continuum wave functions in our study.

\subsection{Selection rules}
\label{selrules}
There are certain geometrical configurations for which the FDCS becomes identically zero, governed by the following selection rules for the transition from the spin-singlet, even-parity $^{1}S^{e}$ ground state to the spin-singlet, odd-parity $^{1}P^{o}$ final state induced by linearly polarized light \cite{maulbetsch1995selection, maulbetsch1993angular}. The orbital angular momentum, $L$ changes from $0$ to $1$ and parity, $\pi$ from 0 to 1, with the total spin, $S$ conserved. For linearly polarized light, choosing the polarization direction as the quantization axis, only the projection of the total orbital angular momentum, $M=0$ component is populated.
\begin{enumerate}
\item \label{sel1} $\hat{\mathbf{k}}_1 \perp \hat{\boldsymbol{\epsilon}}$ and $\hat{\mathbf{k}}_2 \perp \hat{\boldsymbol{\epsilon}}$: This condition corresponds to $\theta_1 = \theta_2 = 90^{\circ}$. When this condition is met, the FDCS vanishes irrespective of the energy sharing between the two ejected electrons. Hence, perpendicular emission of both electrons with respect to the polarization vector is forbidden.
\item \label{sel2}${\mathbf{k}}_1 = -{\mathbf{k}}_2$: This corresponds to exact back-to-back emission. Under this criterion, when ($\pi$ + $S$) is odd, the transition matrix vanishes, and hence the FDCS becomes identically zero. For $^{1}P^{o}$, $\pi= 1$ and $S = 0$, which makes their sum an odd number, therefore leading to vanishing FDCS. This is valid only for an equal energy sharing regime.
\item \label{sel3} $k_1 = k_2$, $\theta_1 = \pi - \theta_2$: Under this equal energy-sharing kinematics along with odd ($\pi$ + $S$)  and even ($\pi$ + $L$) conditions, the transition matrix element evaluates exactly to zero. Because this condition places no restrictions on the azimuthal emission angles $\phi_j$'s, the vanishing cross section is not confined to a coplanar configuration.
\item \label{sel4} $k_1 = k_2$, $\theta_1 = \pi - \theta_2$, and $\phi_1 = \phi_2$: This specific configuration demands vanishing FDCS for the sum of $(\pi + S + M)$ equating to an odd integer. For the present final state, this sum equals 1, yielding zero FDCS.
\item \label{sel5} ${\mathbf{k}}_1 = {\mathbf{k}}_2$: This is a dynamically forbidden condition. As the electrons attempt to escape with identical momenta in the same direction, the correlated Coulomb interaction suppresses the possibility of maintaining such a configuration, thereby forcing the FDCS to vanish.
\end{enumerate}
The first four rules arise from the symmetry consideration, while the rule \ref{sel5} originates from the electron-electron interaction.
The FDCS distributions are expected to satisfy these selection rules.

\section{Results and discussion}
\label{sec3}
Considering the Le-Sech initial ground state, $\psi_{i}$ and three different final state wave functions, $\psi_{BBK}$, $\psi_{DS3C}$ and $\psi_{2CG}$, here we present the FDCS distributions for $\mathrm{H}^{-}$, $\mathrm{He}$, $\mathrm{Li}^{+}$ and $\mathrm{Be}^{2+}$ at different excess energies above the double ionization threshold. The calculations are performed in a coplanar geometry, with the incident photon propagating along the $x$-axis and its polarization vector oriented along the $z$-axis, while the two emitted electrons are confined to the $xz$-plane. Hence, the azimuthal angles $\phi_j = 0^\circ$.  Fig.~\ref{figxz} depicts the geometry under consideration.
\begin{figure}[t]
\centering
\begin{minipage}{0.48\textwidth}
\centering
\includegraphics[width=\textwidth]{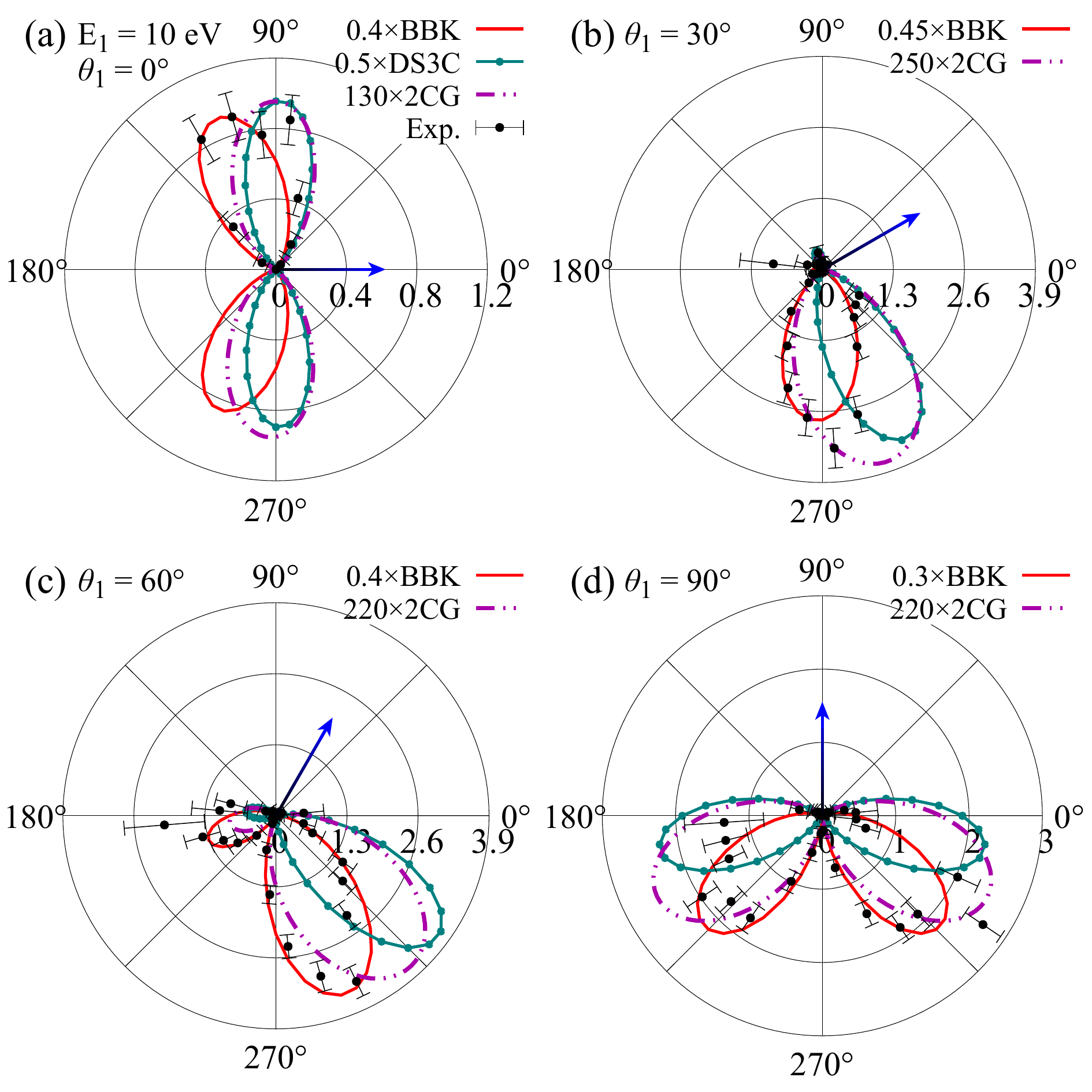}
\caption{The FDCS for the DPI of He at an excess energy, $E_f $ = 20 eV above the double ionization threshold, shared equally between the two ejected electrons, $E_1 = E_2 = 10$ eV. The emission angle of the first electron, $\theta_{1}$ is fixed at (a) $0^\circ$, (b) $30^\circ$, (c) $60^\circ$, and (d) $90^\circ$, indicated by the arrows. The red solid curves, the cyan dot-marked curves, and the purple double dot-dashed curves represent the BBK, DS3C, and 2CG calculations, respectively. The black points with vertical error bars denote the experimental data taken from \cite{brauning1998absolute}. The computed results are scaled with respect to the experimental values in the order of $10^{-5}$ (a.u.), and the corresponding multiplying factors are mentioned alongside the plots.}
\label{He_eql1}
\end{minipage}
\end{figure}
\begin{figure}[t]
\centering
\begin{minipage}{0.48\textwidth}
\centering
\includegraphics[width=\textwidth]{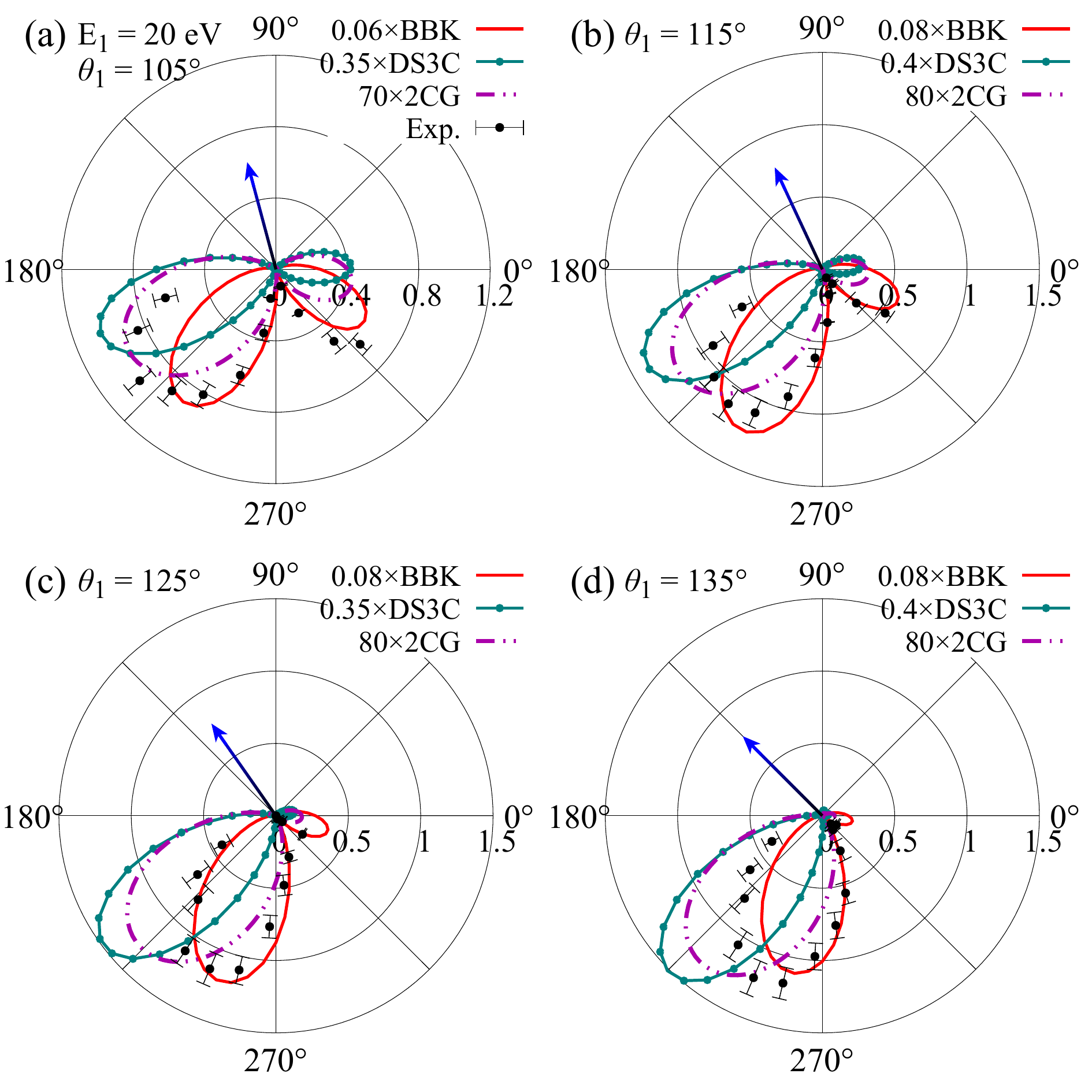}
\caption{Same as Fig.~\ref{He_eql1}, but at an excess energy, $E_f $ = 40 eV above the double ionization threshold, shared equally between the two ejected electrons, $E_1 = E_2 = 20$ eV. The emission angle of the first electron, $\theta_{1}$ is fixed at (a) $105^\circ$, (b) $115^\circ$, (c) $125^\circ$, and (d) $135^\circ$, indicated by the arrows. The experimental data are taken from \cite{cvejanovic2000photodouble}. The computed results are scaled with respect to the experimental values in the order of $10^{-5}$ (a.u.).}
\label{He_eql20}
\end{minipage}
\end{figure}
We calculate the FDCS for both equal and unequal energy sharing scenarios between the two ejected electrons. We examine a highly unequal energy sharing kinematic configuration in which one of the ejected electrons carries away 85\% of the total excess energy, leaving the remaining 15\% to the slower electron.
\begin{figure}[t]
\centering
\begin{minipage}{0.48\textwidth}
\centering
\includegraphics[width=\textwidth]{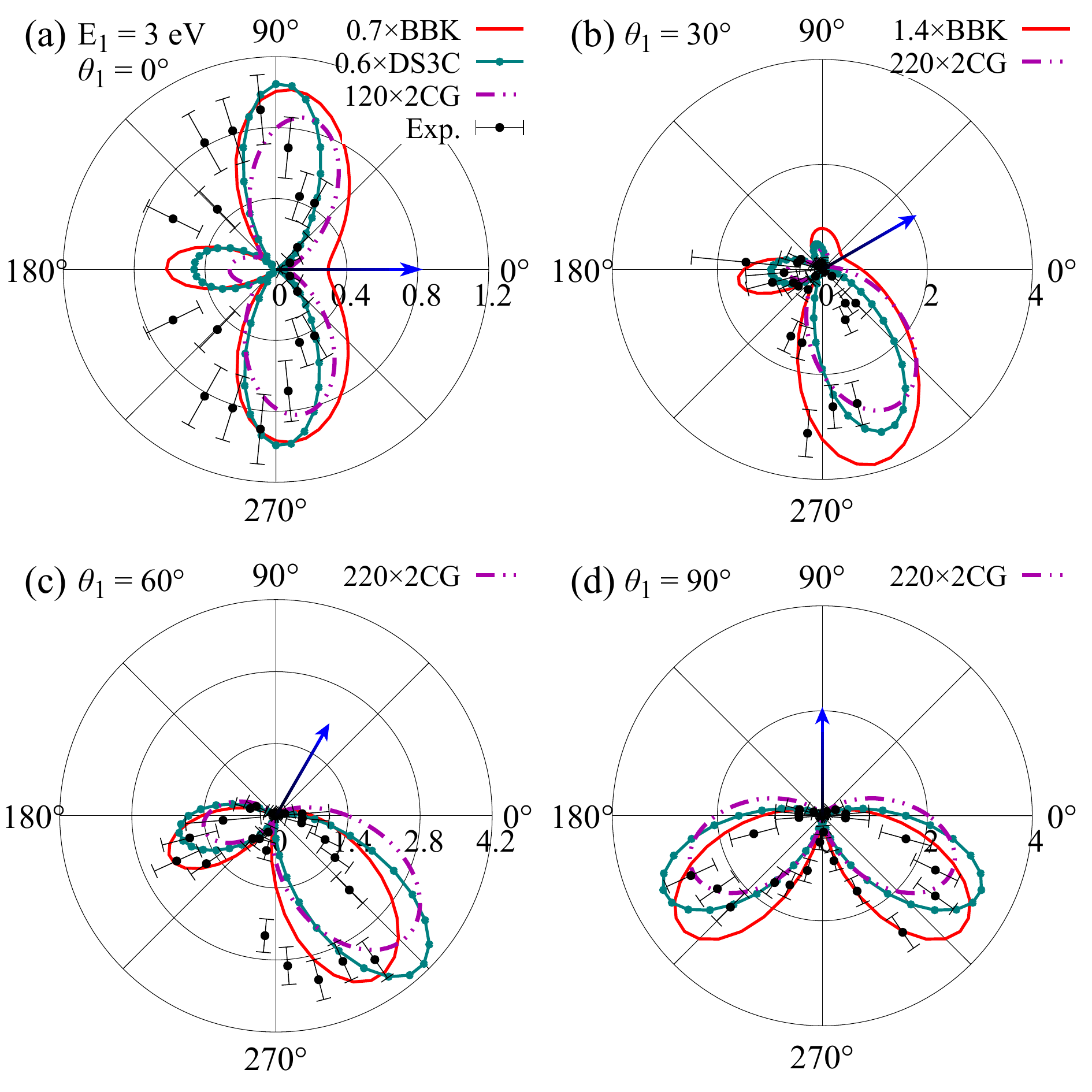}
\caption{Same as Fig.~\ref{He_eql1}, but for unequal energy sharing, $E_1$ = 3 eV, $E_2$ = 17 eV, $E_f$ = 20 eV.}
\label{He_uneql1}
\end{minipage}
\end{figure}
For $\mathrm{He}$, $\mathrm{Li}^{+}$, and $\mathrm{Be}^{2+}$, calculations are presented at an excess energy of 20 eV above threshold . For $\mathrm{H}^{-}$, FDCS is calculated at an excess energy of 10 eV for both energy sharing configurations. The same energy sharing ratio of $\frac{E1}{E2}$ is maintained across the calculations for consistent comparison under equivalent energy partition conditions. The FDCSs are calculated for both fast and slow photoelectrons for the aforementioned targets and compared among themselves. In addition, the same study is performed for $\mathrm{He}$ at an excess energy of 40 eV in the equal energy sharing regime. We first discuss the results for the He atom.
\begin{figure}
\begin{minipage}{0.48\textwidth}
\centering
\includegraphics[width=\textwidth]{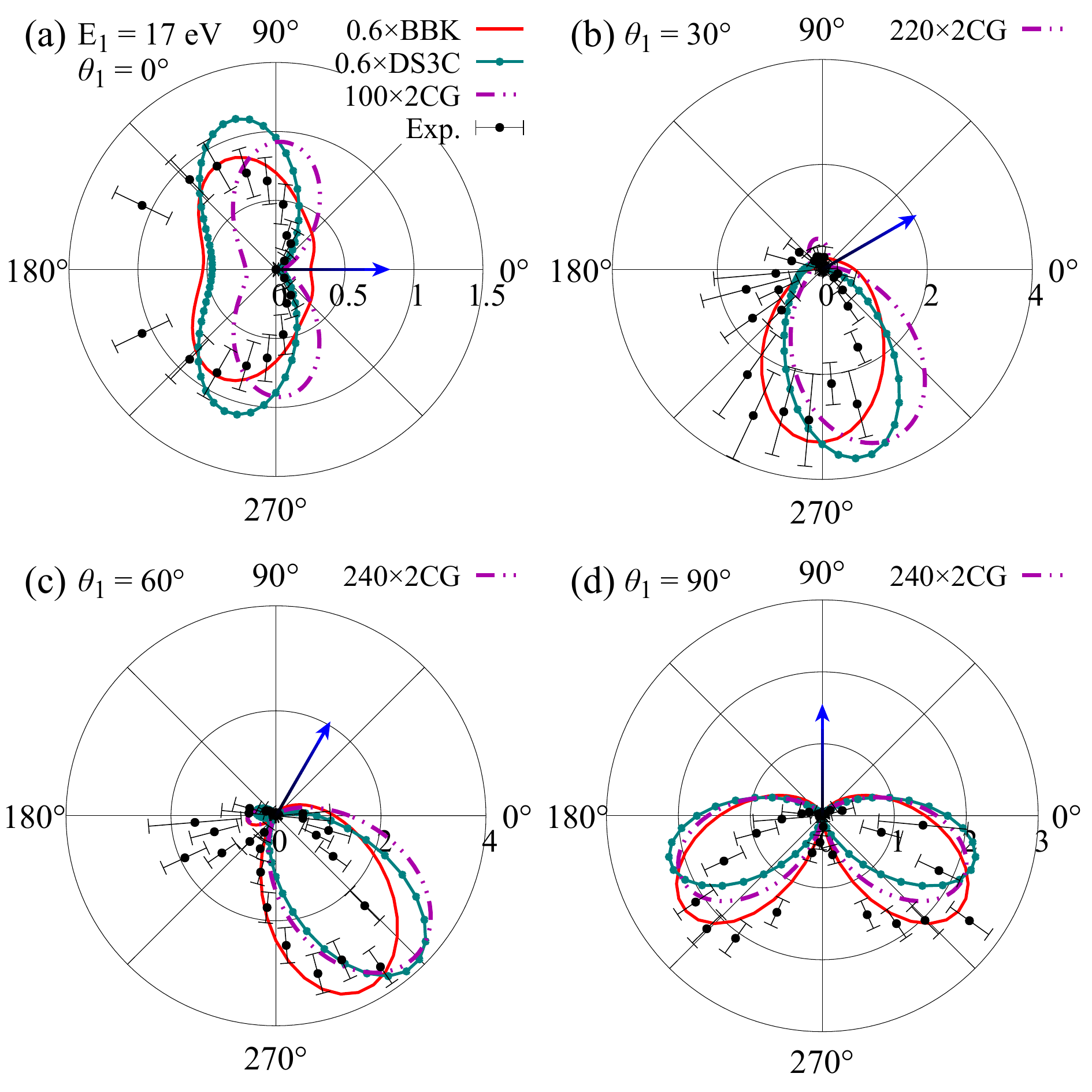}
\caption{Same as Fig.~\ref{He_eql1}, but for unequal energy sharing, $E_1$ = 17 eV, $E_2$ = 3 eV, $E_f$ = 20 eV.}
\label{He_uneql2}
\end{minipage}
\end{figure}

Fig.~\ref{He_eql1} illustrates the FDCSs of He atom for $E_{\gamma}$ = 99.01 eV, evaluated at four fixed emission angles of the first electron, $\theta_1 =0^\circ$, $30^\circ$, $60^\circ$, and $90^\circ$. For each fixed $\theta_1$, the FDCS distribution shows the probability of detecting the second electron as a function of its emission angle, following the ejection of the first electron along that specified direction. The double ionization threshold energy of He is 79.01 eV, and the excess energy, $E_f$ = 20 eV is equally shared between the two ejected electrons, i.e., $E_1 = E_2 = 10$ eV. The experimental data are taken from \cite{brauning1998absolute}, against which the other computational results are normalized. The corresponding scaling factors are given in the labels. The BBK results are seen to be in good agreement with it. Deviations from the experimental data are observed in the DS3C and 2CG calculations. As shown in Fig.~\ref{He_eql1} (b)-(d), at $\theta_1 = 30^\circ, 60^\circ$ and $90^\circ$, the maximum of the 2CG distribution falls between the BBK and DS3C maxima. The FDCSs produced by the 2CG wave function have lower magnitudes compared to the other two wave functions.

\begin{figure}[t]
\centering
\begin{minipage}{0.48\textwidth}
\centering
\includegraphics[width=\textwidth]{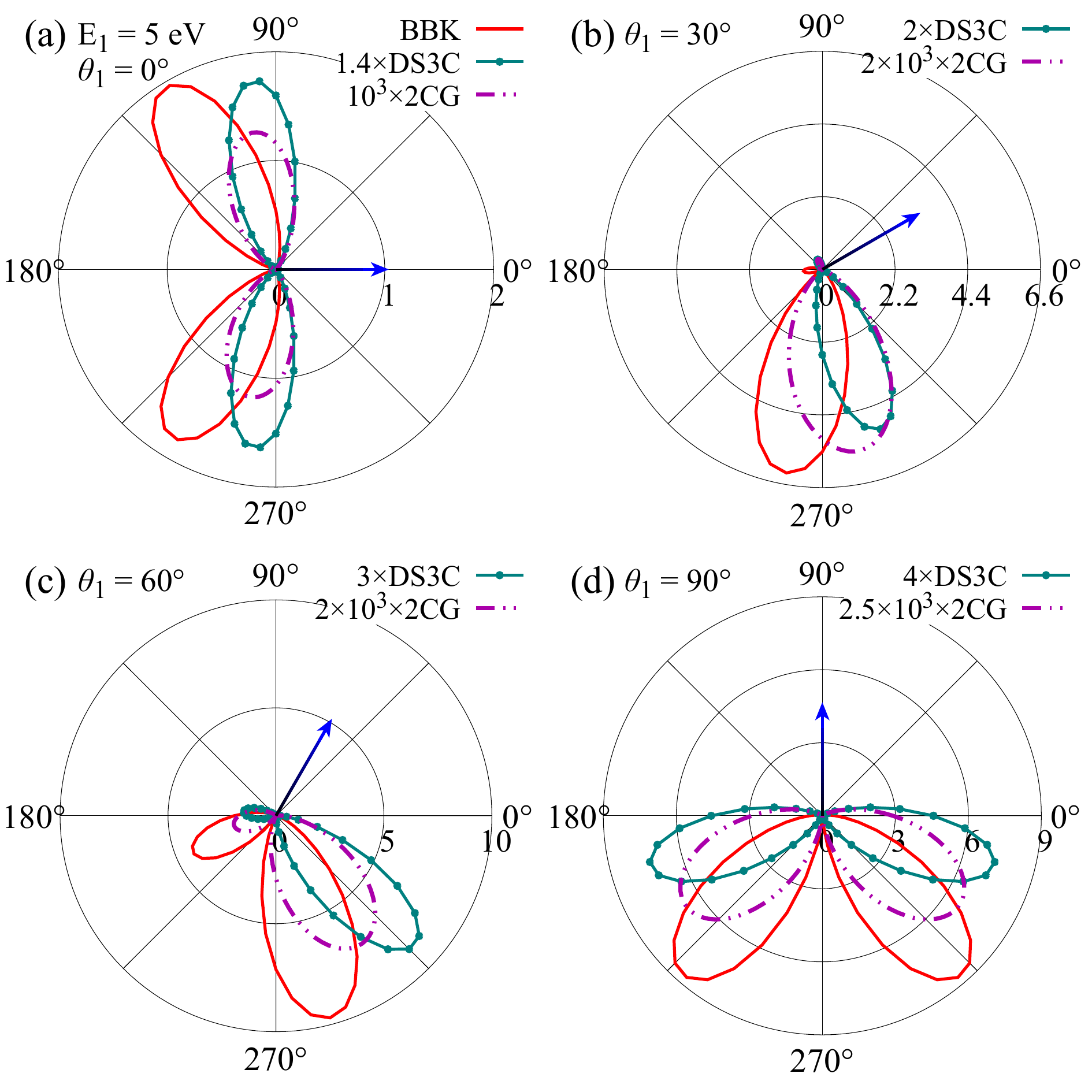}
\caption{The FDCS for the DPI of H$^{-}$ at an excess energy, $E_f $ = 10 eV above the double ionization threshold, shared equally between the two ejected electrons, $E_1 = E_2 = 5$ eV. The emission angle of the first electron, $\theta_{1}$ is fixed at (a) $0^\circ$, (b) $30^\circ$, (c) $60^\circ$, and (d) $90^\circ$, indicated by the arrows. The computed results are scaled with respect to the BBK results in the order of $10^{-3}$ (a.u.).}
\label{H_eql}
\end{minipage}
\end{figure}
\begin{figure}[t]
\centering
\begin{minipage}{0.48\textwidth}
\centering
\includegraphics[width=\textwidth]{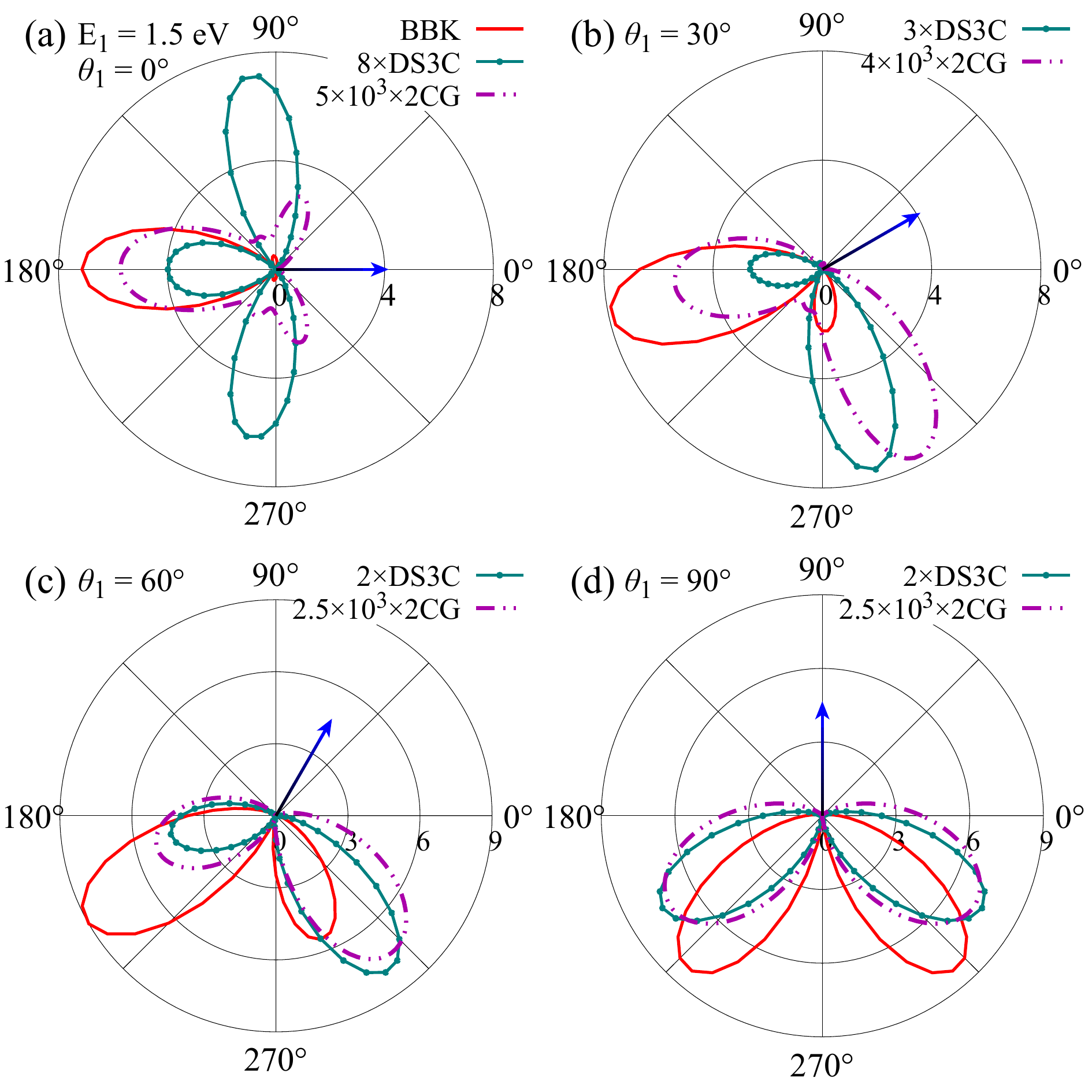}
\caption{Same as Fig.~\ref{H_eql}, but for unequal energy sharing, $E_1$ = 1.5 eV, $E_2$ = 8.5 eV, $E_f$ = 10 eV.}
\label{H_uneql1}
\end{minipage}
\end{figure}
\begin{figure}[t]
\centering
\begin{minipage}{0.48\textwidth}
\centering
\includegraphics[width=\textwidth]{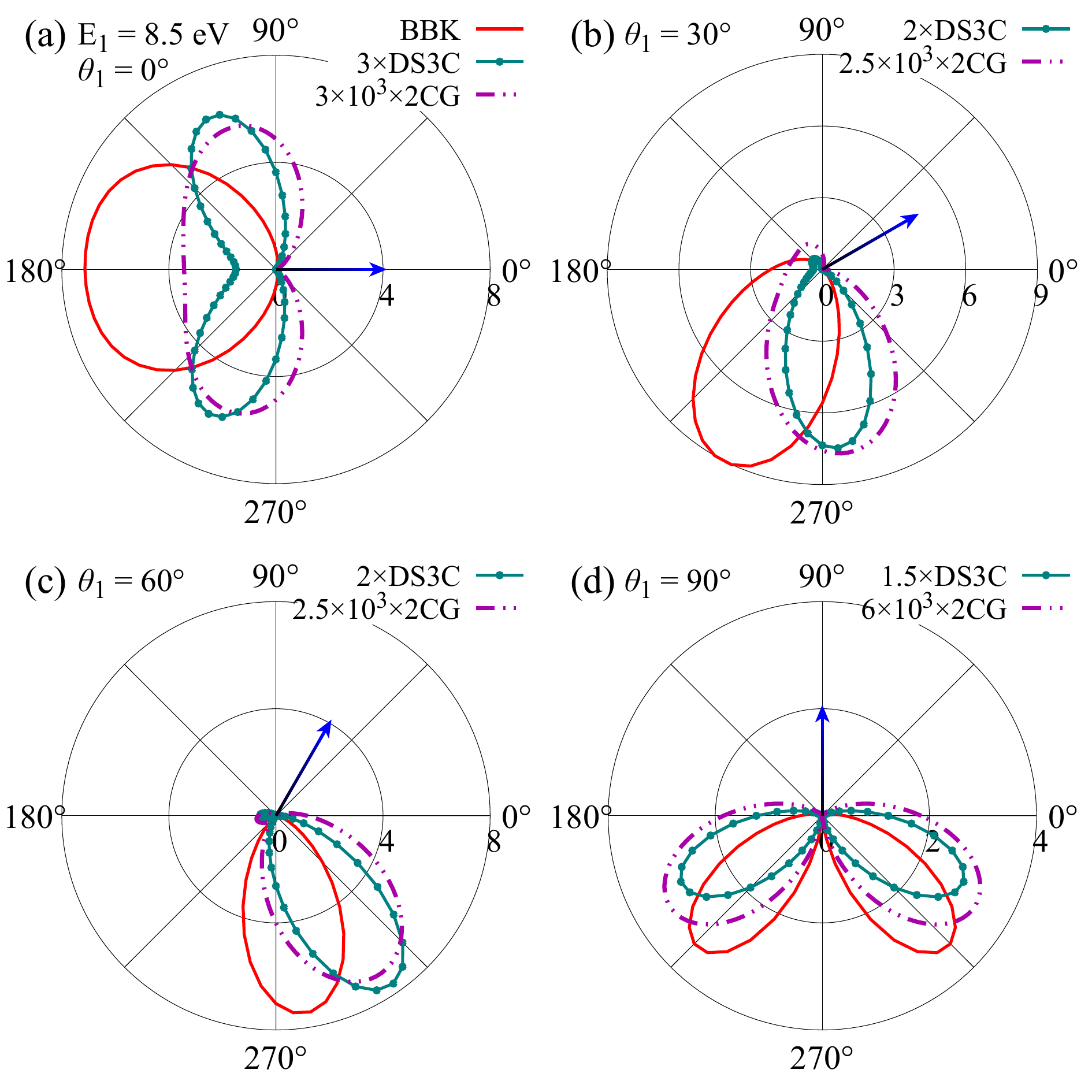}
\caption{Same as Fig.~\ref{H_eql}, but for unequal energy sharing, $E_1$ = 8.5 eV, $E_2$ = 1.5 eV, $E_f$ = 10 eV.}
\label{H_uneql2}
\end{minipage}
\end{figure}
\begin{figure}[t]
\centering
\begin{minipage}{0.48\textwidth}
\centering
\includegraphics[width=\textwidth]{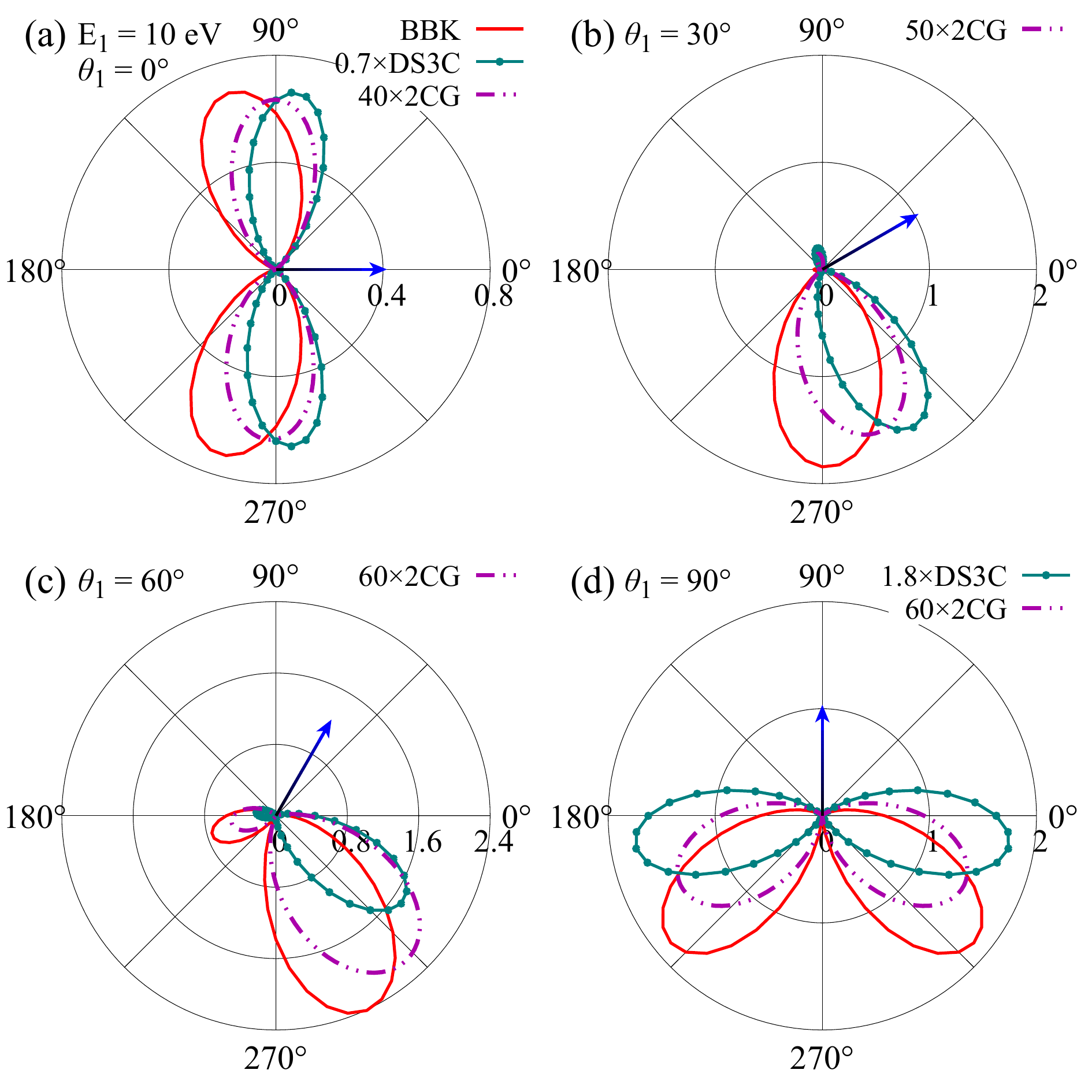}
\caption{The FDCS for the DPI of Li$^{+}$ at an excess energy, $E_f $ = 20 eV above the double ionization threshold, shared equally between the two ejected electrons, $E_1 = E_2 = 10$ eV. The emission angle of the first electron, $\theta_{1}$ is fixed at (a) $0^\circ$, (b) $30^\circ$, (c) $60^\circ$, and (d) $90^\circ$, indicated by the arrows. The computed results are scaled with respect to the BBK results in the order of $10^{-6}$ (a.u.).}
\label{Li_eql}
\end{minipage}
\end{figure}

\begin{figure}[h]
\centering
\begin{minipage}{0.48\textwidth}
\centering
\includegraphics[width=\textwidth]{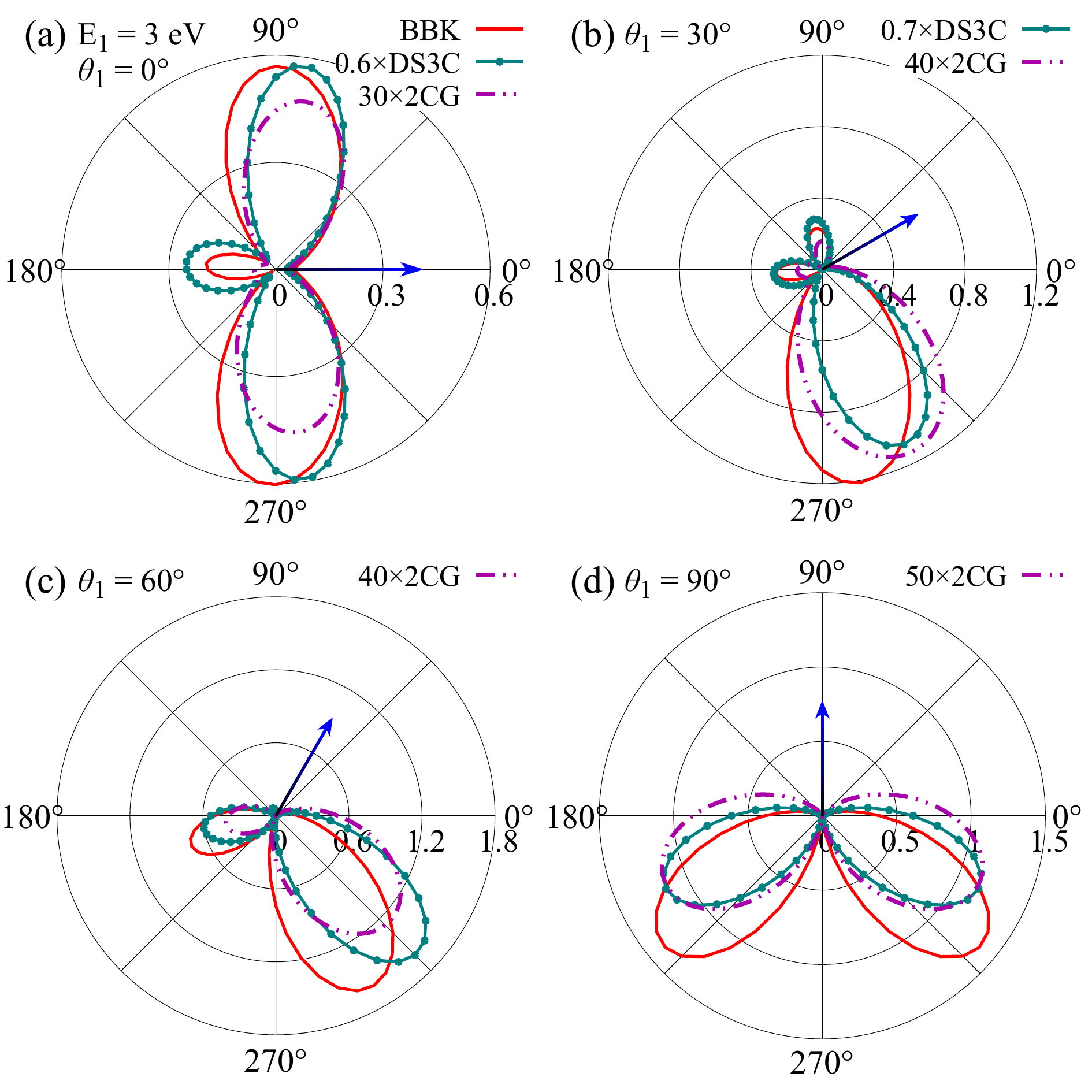}
\caption{Same as Fig.~\ref{Li_eql}, but for unequal energy sharing, $E_1$ = 3 eV, $E_2$ = 17 eV, $E_f$ = 20 eV.}
\label{Li_uneql1}
\end{minipage}
\end{figure}
\begin{figure}[h]
\centering
\begin{minipage}{0.48\textwidth}
\centering
\includegraphics[width=\textwidth]{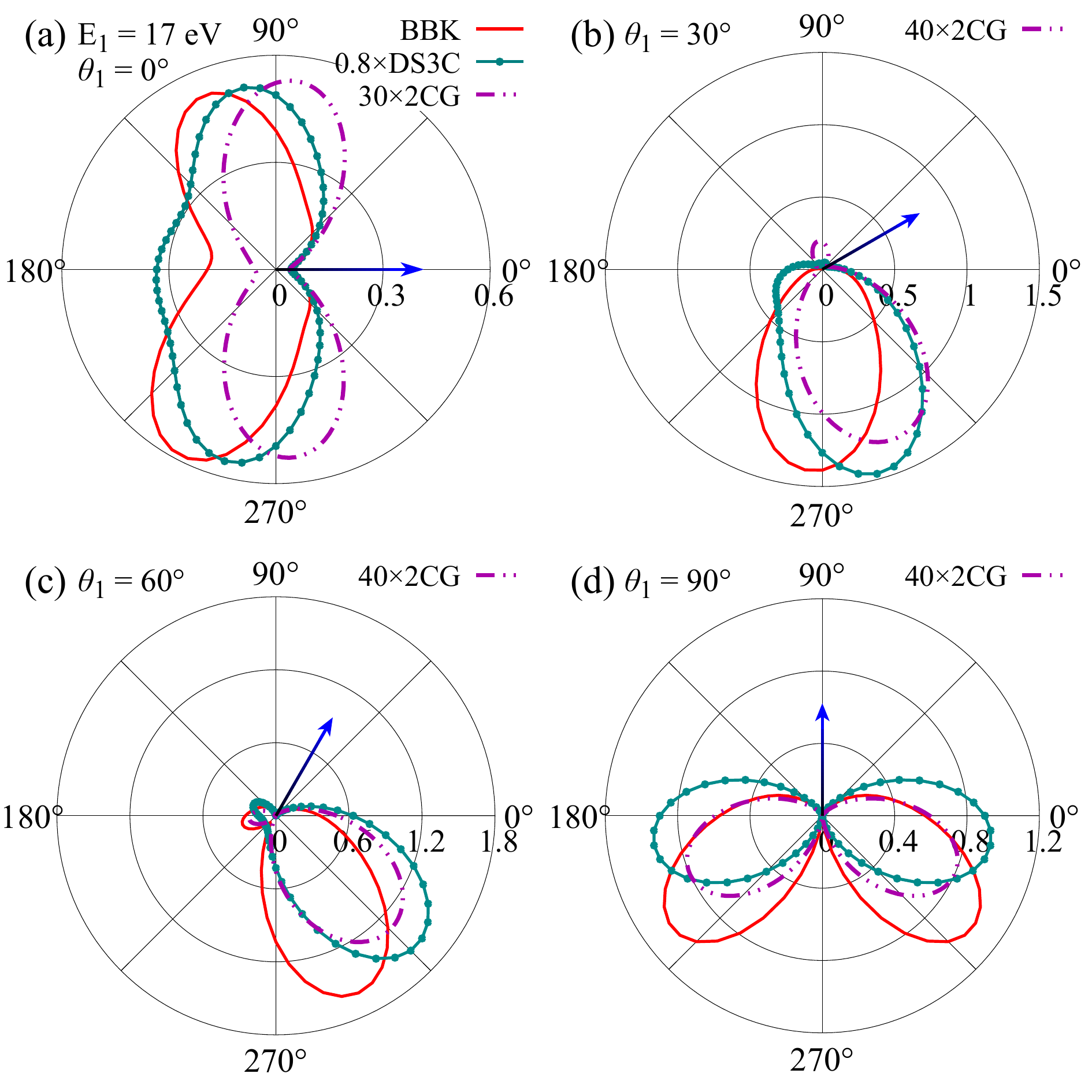}
\caption{Same as Fig.~\ref{Li_eql}, but for unequal energy sharing, $E_1$ = 17 eV, $E_2$ = 3 eV, $E_f$ = 20 eV.}
\label{Li_uneql2}
\end{minipage}
\end{figure}
The fundamental shapes of all theoretical angular distributions are strictly governed by the overlapping symmetry and dynamics-driven selection rules \ref{selrules}. The back-to-back emission demands vanishing FDCS at $ \theta_2 =180^\circ$, $210^\circ$, $240^\circ$ and $270^\circ$ for $\theta_1 =0^\circ$, $30^\circ$, $60^\circ$ and $90^\circ$, respectively. These FDCS patterns produced by all three final states satisfy the selection rule \ref{sel2}. Rule \ref{sel3} and \ref{sel4} force cross sections to be identically zero at $ \theta_2 =180^\circ$, $150^\circ$, $120^\circ$ and $90^\circ$, respectively for the same set of $\theta_1$. All three distributions satisfy these rules as well. The electron-electron Coulomb repulsion defined by Rule \ref{sel5} restricts the two electrons from escaping with identical momenta in the same direction. This results in an absolute zero FDCS along the emission direction of the fixed electron, $\theta_1 = \theta_2$. All evaluated theoretical models accurately capture this dynamical suppression. The Selection rule \ref{sel1} is applicable to $\theta_1 = 90^\circ$ (see Fig.~\ref{He_eql1}(d)), which imposes a vanishing cross section for the emission of the two electrons perpendicular to the polarization vector. This is also satisfied by all the theoretical models.

In Fig.~\ref{He_eql20}, we present the FDCS distributions of He at an excess energy of $40$ eV for $E_1 = E_2= 20$ eV for a set of fixed emission angles $ \theta_1 =105^\circ$, $115^\circ$, $125^\circ$, and $135^\circ$. Normalization of the theoretical models is based on the experimental data taken from \cite{cvejanovic2000photodouble}. We observe comparatively better agreement between the BBK calculations and the experimental data than the DS3C and 2CG results. We also find that the suitable selection rules \ref{selrules} are well satisfied by the cross section distributions. The selection rule \ref{sel2} for the back-to-back emission demands zero cross section for $\theta_2 = 285^\circ$, $295^\circ$, $305^\circ$, and $315^\circ$ for this set of $\theta_1$, respectively. Also, FDCS is zero for $\theta_2 = 75^\circ$, $65^\circ$, $55^\circ$, and $45^\circ$ according to rule \ref{sel3} and \ref{sel4}. Along with these, for $\theta_1 = \theta_2$ also, FDCS becomes zero, fulfilling the selection rule \ref{sel5}.
%
\begin{figure}[t]
\centering
\begin{minipage}{0.48\textwidth}
\centering
\includegraphics[width=\textwidth]{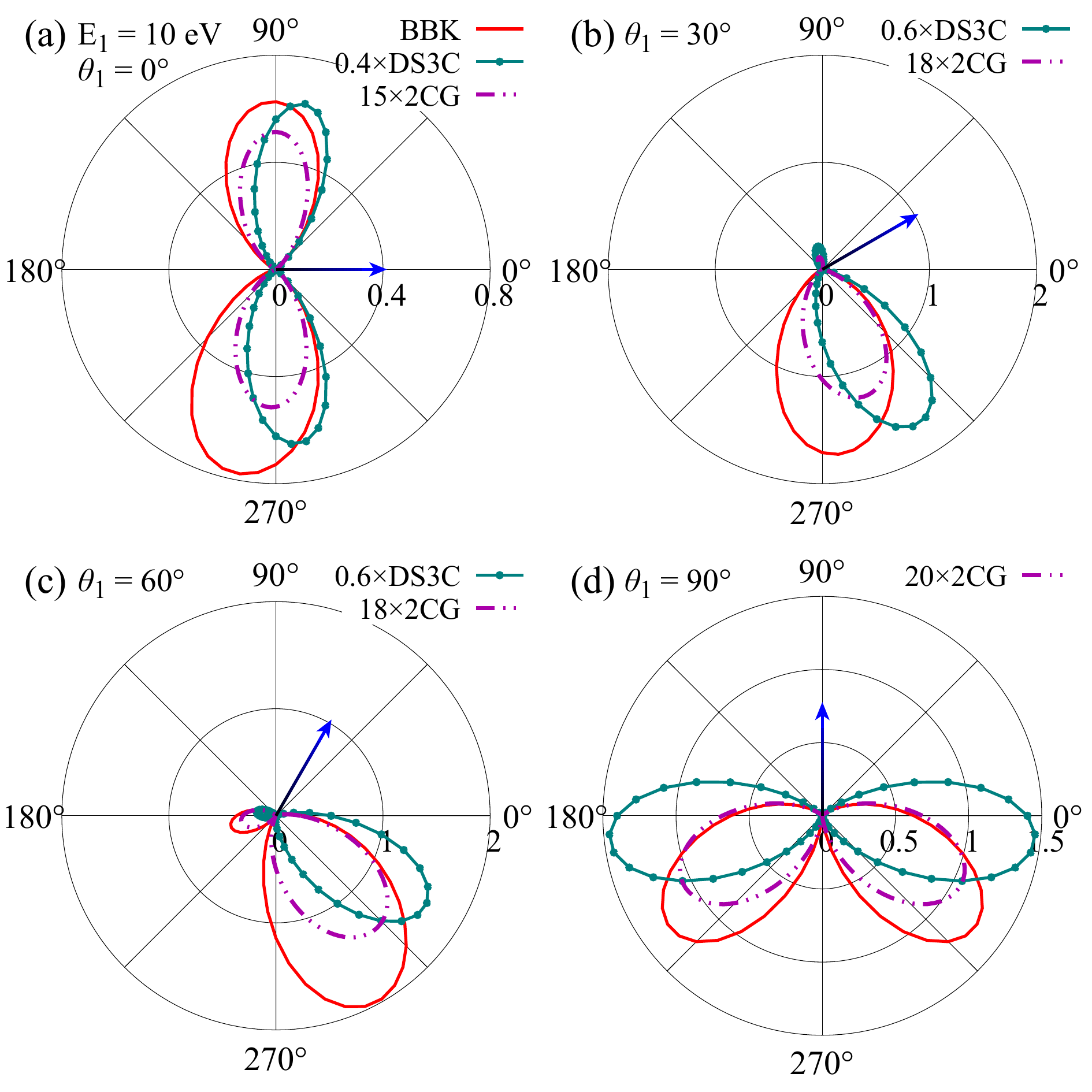}
\caption{The FDCS for the DPI of Be$^{2+}$ at an excess energy, $E_f $ = 20 eV above the double ionization threshold, shared equally between the two ejected electrons, $E_1 = E_2 = 10$ eV. The emission angle of the first electron, $\theta_{1}$ is fixed at (a) $0^\circ$, (b) $30^\circ$, (c) $60^\circ$, and (d) $90^\circ$, indicated by the arrows. The computed results are scaled with respect to the BBK results in the order of $10^{-7}$ (a.u.).}
\label{Be_eql}
\end{minipage}
\end{figure}

Fig.~\ref{He_uneql1} shows the FDCS of He at an excess energy of 20 eV for unequal energy sharing, $E_1 = 3$ eV and $E_2 = 17$ eV. The emission angle of the slow electron, $\theta_1$ is kept fixed at $0^\circ$, $30^\circ$, $60^\circ$, and $90^\circ$, and the angular distributions of the fast electron are evaluated. Conversely, in Fig.~\ref{He_uneql2}, the FDCS for $E_1 =17$ eV and $E_2 = 3$ eV are presented for the same set of $\theta_1$ to obtain the angular distributions of the slow electron. In both kinematic regimes, the BBK wave function yields results that closely match available experimental data, whereas the 2CG model continues to underestimate the experimental magnitudes. Moreover, the selection rule \ref{sel1} is satisfied by all theoretical models, although other rules are not applicable for the unequal energy sharing regimes. 
\begin{figure}[t]
\centering
\begin{minipage}{0.48\textwidth}
\centering
\includegraphics[width=\textwidth]{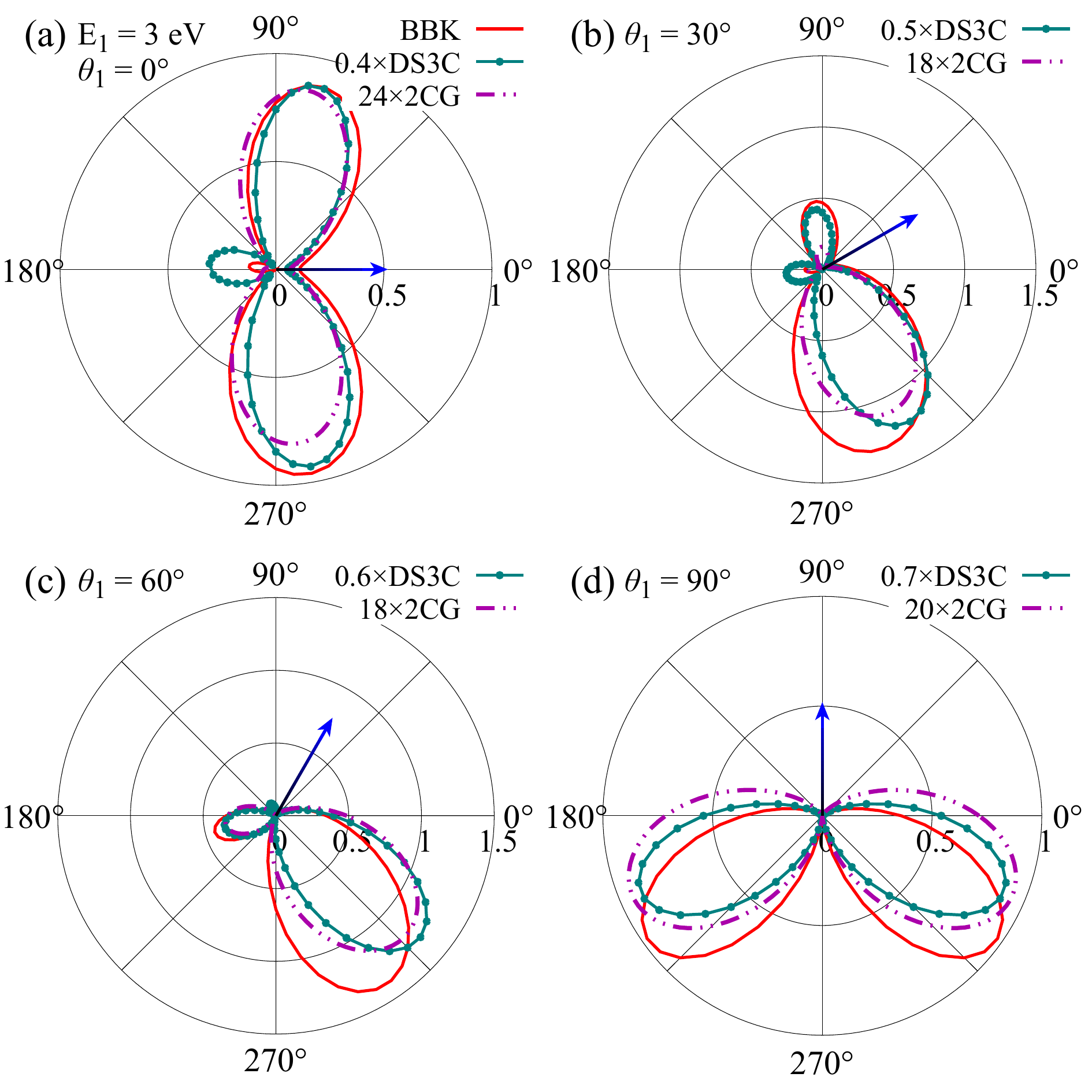}
\caption{Same as Fig.~\ref{Be_eql}, but for unequal energy sharing, $E_1$ = 3 eV, $E_2$ = 17 eV, $E_f$ = 20 eV.}
\label{Be_uneql1}
\end{minipage}
\end{figure}
\begin{figure}[t]
\centering
\begin{minipage}{0.48\textwidth}
\centering
\includegraphics[width=\textwidth]{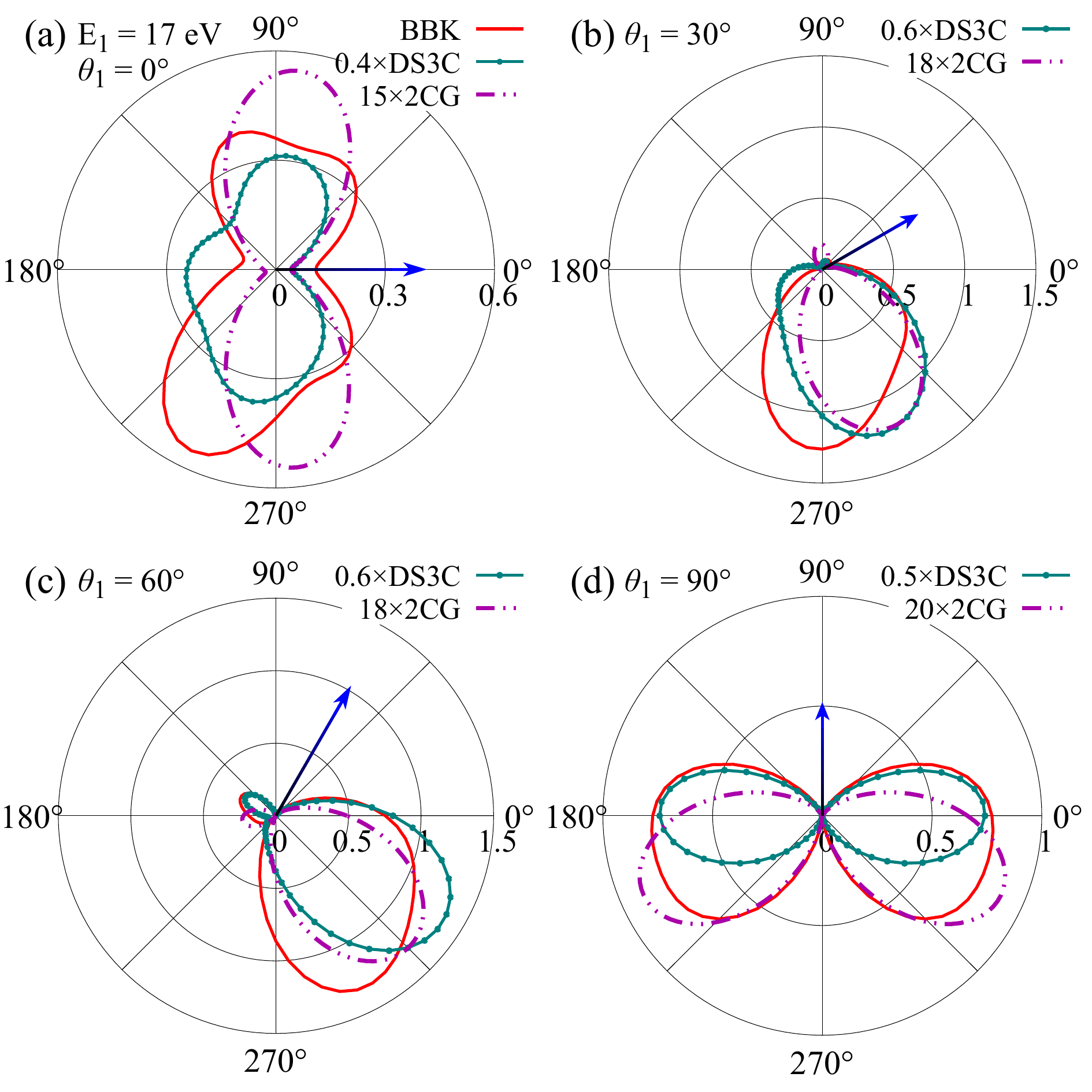}
\caption{Same as Fig.~\ref{Be_eql}, but for unequal energy sharing, $E_1$ = 17 eV, $E_2$ = 3 eV, $E_f$ = 20 eV.}
\label{Be_uneql2}
\end{minipage}
\end{figure}

In the preceding analysis of the He atom, experimental measurements are available for the kinematic configurations considered, and the calculated FDCS distributions have been scaled to the corresponding data. Since the BBK calculations consistently show closer agreement with the available experimental data for both equal and unequal energy-sharing configurations, we adopt the BBK results as the reference for the remaining target systems for which experimental data are not available. Consequently, the DS3C and 2CG results are normalized relative to the BBK predictions.

We next perform the FDCS calculations for the weakly bound H$^{-}$ ion for the equal energy sharing regime with $E_1 = E_2 =  5$ eV considering an incoming photon energy of $24.36$ eV, for which the effects of the electron-electron correlations are the strongest among the targets considered \cite{banyard1969analysis}. The double ionization threshold energy of H$^{-}$ is $14.36$ eV. Fig.~\ref{H_eql} shows the results for the same three analytical final state wave functions. The results follow the same pattern as the equal energy description of the He atom. The 2CG wave function substantially underestimates the magnitude of the cross sections. This follows from the structure of the 2CG wave function. The electron-electron interaction is represented only by the constant Gamow factor, and the $r_{12}$-dependent part of the BBK correlation factor is absent. The weak attraction of the single unit of nuclear charge makes this part of the final state more important for H$^-$, so omitting it has a larger effect on the magnitude. Nonetheless, the cross section distributions preserve the selection rules for all fixed $\theta_1$ angles.
 
To examine the highly asymmetric energy sharing condition, in Fig.~\ref{H_uneql1} we calculate the FDCS for the fast electron carrying 85\% of the total available energy, i.e. $E_2 = 8.5$ eV, leaving the remaining 15\% energy to the first electron, i.e. $E_1 = 1.5$ eV. The FDCS distributions show the strongest dependence on the final-state wave function found so far. For the $\theta_1 = 0^\circ$ configuration shown in Fig.~\ref{H_uneql1}(a), the BBK and 2CG models produce peak in the same direction, around $\theta_2 = 180^\circ$, whereas DS3C produces dominant lobes near $100^\circ$ and $260^\circ$. For $\theta_1 = 30^\circ$ and $60^\circ$, as shown in Fig.~\ref{H_uneql1}(b)-(c), the DS3C and 2CG models give rise to peaks at completely different positions from the BBK model. At $\theta_1=90^\circ$ corresponding to Fig.~\ref{H_uneql1}(d), the DS3C and 2CG distributions align exactly, with a measurable deviation from the BBK one. The cross section vanishes at the perpendicular configurations associated with rule \ref{sel1}.
 
Fig.~\ref{H_uneql2} presents the FDCS of H$^{-}$ ion for the unequal energy sharing case, $E_1 = 8.5$ eV and $E_2 = 1.5$ eV. At $\theta_1 = 0^\circ$ in Fig.~\ref{H_uneql2}(a), the BBK model gives a broader peak than that obtained for the previously discussed energy sharing configuration. The DS3C wave function, in contrast, produces its peaks near $\theta_2 = 112^\circ$ and $245^\circ$ with decreasing cross section near $\theta_2 = 180^{\circ}$. The 2CG wave function shows a similar two-lobe structure, but with a shallower depression near $\theta_2 = 180^{\circ}$. Although at other angles the DS3C and 2CG wave functions agree very well, the deviation of the peak positions predicted by these two models from the BBK result persists. For all configurations, the 2CG wave function underestimates the cross sections, showing a substantially larger discrepancy compared with the other target systems. In a work, Yip \textit{et al.} \cite{PhysRevA.75.042715} studied equal and (15\%-85\%) \& (85\%-15\%) unequal energy sharing regime for different excess energy. The trends of their results support the FDCS distributions of the BBK wave function of our energy consideration.
Collectively, these findings highlight the distinctive behavior of the H$^{-}$ ion. With only one unit of nuclear charge, the attraction between each electron and the nucleus is relatively weak, while the electron–electron interaction remains significant. This makes the FDCS more sensitive to the treatment of electron–electron and electron–nucleus interactions in the final state wave function. Eventually, the discrepancies between the theoretical models are observed to be far more pronounced than in the neutral He.

In Fig.~\ref{Li_eql}, we present the FDCS of Li$^{+}$ at an excess energy of $20$ eV for equal energy sharing, $E_1 = E_2= 10$ eV keeping the emission angles of the first electron, $\theta_1$ fixed at $0^\circ$, $30^\circ$, $60^\circ$, and $90^\circ$. The double ionization threshold energy of Li$^{+}$ is 198.86 eV. There exists a noticeable discrepancy in the predicted positions of the FDCS maxima, as the peak positions predicted by DS3C and 2CG are constantly shifted relative to the BBK curves. In each $\theta_1$, the peaks predicted by the 2CG model lie between the other two peaks. Although the overall shapes of the distributions are consistent among themselves, the 2CG model continues to underestimate the magnitudes of the absolute cross-sections. 

Next, we compute the FDCS for the unequal energy sharing regime, where the excess energy is shared highly asymmetrically, with $3$ eV carried by the first electron and $17$ eV by the second electron. Fig.~\ref{Li_uneql1} displays all three theoretical calculations for this configuration for the same set of $\theta_1$. The peak positions predicted by the DS3C and 2CG wave functions show close agreement with each other, but small deviations in the peak positions are observed for large $\theta_1$ when compared with the BBK results. The FDCS distributions for the slow electron carrying energy $E_2=$ 3 eV are illustrated in Fig.~\ref{Li_uneql2}. For the $\theta_1=0^\circ$, the BBK and 2CG wave functions predict a dip in the vicinity of $\theta_2= 180^\circ$, with their respective peak positions differing by a noticeable difference, whereas the DS3C wave function predicts a bump, with its peak lying between those of the BBK and 2CG models. For the remaining $\theta_1$ angles, as illustrated in Fig.~\ref{Li_uneql2}(b)-(d), we see similar deviations in the peak positions of the DS3C and 2CG models from those predicted by the BBK model, as observed for the He atom. 

We now move to our last target, which is Be$^{2+}$ ion, whose double ionization threshold energy is $371.61$ eV. We consider an incoming photon of energy $391.61$ eV. Fig.~\ref{Be_eql} represents the FDCS distributions for our three models for the equal energy sharing configuration. Consistent with the previously analyzed targets, similar deviations persist in the predicted peak positions for $\theta_1 = 30^\circ $ and $60^\circ$, as shown in Fig.~\ref{Be_eql}(b)-(c), where the DS3C and 2CG models show peak positions shifted relative to the BBK results. Although for large $\theta_1$, significant deviation is noticed for the DS3C model, however, for $\theta_1 = 0^\circ $ and $90^\circ$ (Fig.~\ref{Be_eql}(a) and (d), respectively), no such deviation is observed in the 2CG results. Moreover, the zeros in the cross section distributions imposed by the selection rules remain unchanged as observed earlier for the other three targets, despite the stronger nuclear potential of the Be$^{2+}$ ion.

Fig.~\ref{Be_uneql1} represents the FDCS of Be$^{2+}$ ion for the unequal energy sharing case, $E_1= 3$ eV and $E_2 = 17$ eV as a function of the emission angle, $\theta_2$ of the fast electron. The emission angles of the slow electron, $\theta_1$ are again fixed in the same directions considered previously with respect to the polarization axis, and the fast electron is detected. All three models show excellent agreement with each other for $\theta_1= 0^\circ$ in Fig.~\ref{Be_uneql1}(a). Across all the remaining $\theta_1$ angles, 2CG and DS3C predict peaks in the same respective $\theta_2$ directions, with small differences from the BBK predictions. In Fig.~\ref{Be_uneql2}, FDCS results in terms of the emission angle $\theta_2$ of the slow electron carrying energy, $E_2= 3$ eV are reported. For all $\theta_1$, the BBK model yields wider lobes compared to the previous unequal energy sharing regime. As seen in Fig.~\ref{Be_uneql2}(a), in case of $\theta_1=0^\circ$, a small spike is observed around $\theta_2 = 180^\circ$ in the DS3C calculation, whereas for the BBK and 2CG models there exists a dip. For $\theta_1 = 0^\circ$ and $30^\circ$ corresponding to Fig.~\ref{Be_uneql2}(a)-(b), the peaks for DS3C and 2CG are closely aligned in the same direction, but small differences in the peak positions are found relative to the BBK prediction. As observed from Fig.~\ref{Be_uneql2}(c), in the $\theta_1 = 60^\circ$ calculation, the 2CG peak lies between those generated by the other two models. On the other hand, for $\theta_1 = 90^\circ$ in Fig.~\ref{Be_uneql2}(d), peaks predicted by the DS3C and 2CG come under the broad symmetric lobe structure.

A comparison of panels (a) in Figs.~\ref{He_eql1}, \ref{H_eql}, \ref{Li_eql}, and \ref{Be_eql}, together with the corresponding comparison of panels (d) reveals an interesting observation. For $\theta_1 = 0^\circ$ and $90^\circ$, we get a symmetric two-lobe structure for all three wave functions; with increasing $Z$, each lobe broadens, and the angular separation between the two lobes grows. The unequal energy sharing results from panels (a) in Figs.~\ref{He_uneql1}, \ref{H_uneql1}, \ref{Li_uneql1} and \ref{Be_uneql1} show that, for $\theta_1 = 0^\circ$, the BBK distribution of H$^-$ consists of a single dominant lobe in the backward direction, whereas the DS3C exhibits two prominent lobes with respect to the polarization axis, with a minor backward lobe. The 2CG wave function also generates three lobes. The three wave functions thus differ in the overall shape of the distribution, and not merely in the position of the peaks. With increasing $Z$, BBK develops the two lobes and retains the backward lobe only as a subdominant feature, so that for He, Li$^+$ and Be$^{2+}$, all three wave functions share the same overall structure. In contrast, as observed from Figs.~\ref{He_uneql1}(d),\ref{H_uneql1}(d), \ref{Li_uneql1}(d) and \ref{Be_uneql1}(d), at $\theta_1 = 90^\circ$, the two-lobe structure is retained for all targets and models. For the other unequal energy sharing configuration in Figs.~\ref{He_uneql2}(a),\ref{H_uneql2}(a), \ref{Li_uneql2}(a) and \ref{Be_uneql2}(a), with increasing $Z$, the BBK distribution at $\theta_1 = 0^\circ$ evolves from a single broad peak near $\theta_2 = 180^\circ$ into a two-lobe structure with a central dip. DS3C evolves in the opposite sense, the dip it shows for H$^-$ gradually gives way to a bump near $180^\circ$ for the heavier ions. Hence, $Z$ dependence is visible in the FDCS distributions along with the final state description.

\section{Conclusion}
\label{sec4}
In this paper, double photoionization of He and three He-like targets, induced by linearly polarized light has been studied using three different final state continuum wave functions in the length gauge. We considered both symmetric and asymmetric energy sharing conditions, keeping the emission angle of the first electron $\theta_1$ fixed in some particular directions, and calculated FDCS as a function of the emission angle of the other electron $\theta_2$. We first evaluated the FDCS of He atom for which experimental data are available. This allowed us to identify the most appropriate double-continuum state among the three functions considered here.  In a work, Lucey \textit{et al.} \cite{lucey1998gauge} addressed the gauge dependence of the cross section distributions. Again, these distributions are sensitive to the choice of the double-continuum state. In another theoretical work, Kornberg \textit{et al.} found good agreement in the angular pattern between the three-Coulomb wave function and the DS3C model in the velocity gauge \cite{kornberg1999electron}. In our study, we observe convincing outcomes that establish the BBK wave function as a better choice for the final state continuum wave function in the length gauge. Considering the BBK results as a reference to normalize the other two results for those kinematics where experimental data are unavailable, we find that the 2CG model underestimates the cross sections. The scaling factors decrease with increasing $Z$. But, in most geometrical cases, DS3C and 2CG wave functions predict peaks in the same direction of $\theta_2$. The magnitude of the cross sections show a gradual reduction as $Z$ increases. Even though there are differences in the angular positions of the maxima and in their overall magnitudes, the selection rule-imposed zeros are still consistently reproduced. Overall, the results indicate that the angular structure is robust, whereas the detailed peak positions, widths, and magnitudes remain sensitive to the choice of the correlated final state wave function.
The current findings establish a basis for extending this investigation to double photoionization induced by twisted photons \cite{PhysRevA.45.8185} in the length gauge. To this end, the BBK wave function will be used to examine how photon's orbital angular momentum affects the FDCS distributions.

\section*{ACKNOWLEDGEMENT}
The authors acknowledge the ``CHANDRA" and ``JAYANT" HPC server facilities provided by Birla Institute of Technology and Science-Pilani, Pilani Campus, Rajasthan.

\bibliographystyle{apsrev4-2}   
\bibliography{ref}             

@article{PhysRevLett.67.820,
  title = {Angular correlations in near-threshold double photoionization of krypton},
  author = {Mazeau, J. and Selles, P. and Waymel, D. and Huetz, A.},
  journal = {Phys. Rev. Lett.},
  volume = {67},
  issue = {7},
  pages = {820--823},
  numpages = {0},
  year = {1991},
  month = {Aug},
  publisher = {American Physical Society},
  doi = {10.1103/PhysRevLett.67.820},
  url = {https://link.aps.org/doi/10.1103/PhysRevLett.67.820}
}

@article{byron1967multiple,
  title={Multiple ionization processes in helium},
  author={Byron Jr, FW and Joachain, Charles J},
  journal={Physical Review},
  volume={164},
  number={1},
  pages={1},
  year={1967},
  publisher={APS},
  DOI= {https://doi.org/10.1103/PhysRev.164.1 }
}

@article{J_S_Briggs_2000,
doi = {10.1088/0953-4075/33/1/201},
url = {https://doi.org/10.1088/0953-4075/33/1/201},
year = {2000},
month = {jan},
publisher = {},
volume = {33},
number = {1},
pages = {R1},
author = {J S Briggs and V Schmidt},
title = {Differential cross sections for photo-double-ionization 
of the helium atom},
journal = {Journal of Physics B: Atomic, Molecular and Optical Physics}
}

@article{PhysRevA.48.R1733,
  title = {Probing electron correlations in double photoionization of He at intermediate energies},
  author = {Berrah, N. and Heiser, F. and Wehlitz, R. and Levin, J. and Whitfield, S. B. and Viefhaus, J. and Sellin, I. A. and Becker, U.},
  journal = {Phys. Rev. A},
  volume = {48},
  issue = {3},
  pages = {R1733(R)--R1736(R)},
  numpages = {0},
  year = {1993},
  month = {Sep},
  publisher = {American Physical Society},
  doi = {10.1103/PhysRevA.48.R1733},
  url = {https://link.aps.org/doi/10.1103/PhysRevA.48.R1733}
}

@article{PhysRevLett.70.3008,
  title = {Energy- and angle-resolved double photoionization in helium},
  author = {Schwarzkopf, O. and Kr\"assig, B. and Elmiger, J. and Schmidt, V.},
  journal = {Phys. Rev. Lett.},
  volume = {70},
  issue = {20},
  pages = {3008--3011},
  numpages = {0},
  year = {1993},
  month = {May},
  publisher = {American Physical Society},
  doi = {10.1103/PhysRevLett.70.3008},
  url = {https://link.aps.org/doi/10.1103/PhysRevLett.70.3008}
}

@article{bolognesi2001complementary,
  title={Complementary TDCS for the photo-double ionization of He at 40 eV above the threshold in unequal energy-sharing conditions},
  author={Bolognesi, P and Camilloni, R and Coreno, M and Turri, G and Berakdar, J and Kheifets, AS and Avaldi, L},
  journal={Journal of Physics B: Atomic, Molecular and Optical Physics},
  volume={34},
  number={15},
  pages={3193--3203},
  year={2001},
  DOI = {10.1088/0953-4075/34/15/321}
}

@article{PhysRevLett.67.3764,
  title = {Electron-energy and -angular distributions in the double photoionization of helium},
  author = {Wehlitz, R. and Heiser, F. and Hemmers, O. and Langer, B. and Menzel, A. and Becker, U.},
  journal = {Phys. Rev. Lett.},
  volume = {67},
  issue = {27},
  pages = {3764--3767},
  numpages = {0},
  year = {1991},
  month = {Dec},
  publisher = {American Physical Society},
  doi = {10.1103/PhysRevLett.67.3764},
  url = {https://link.aps.org/doi/10.1103/PhysRevLett.67.3764}
}

@article{PhysRevA.51.R2676,
  title = {Absolute triply differential cross sections for double photoionization of helium at 10, 20, and 52.9 eV above threshold},
  author = {Pont, Marcel and Shakeshaft, Robin},
  journal = {Phys. Rev. A},
  volume = {51},
  issue = {4},
  pages = {R2676(R)--R2679(R)},
  numpages = {0},
  year = {1995},
  month = {Apr},
  publisher = {American Physical Society},
  doi = {10.1103/PhysRevA.51.R2676},
  url = {https://link.aps.org/doi/10.1103/PhysRevA.51.R2676}
}

@article{PhysRevA.75.042715,
  title = {Single and triple differential cross sections for double photoionization of ${\mathrm{H}}^{\ensuremath{-}}$},
  author = {Yip, F. L. and Horner, D. A. and McCurdy, C. W. and Rescigno, T. N.},
  journal = {Phys. Rev. A},
  volume = {75},
  issue = {4},
  pages = {042715},
  numpages = {13},
  year = {2007},
  month = {Apr},
  publisher = {American Physical Society},
  doi = {10.1103/PhysRevA.75.042715},
  url = {https://link.aps.org/doi/10.1103/PhysRevA.75.042715}
}

@article{Anatoli_S_Kheifets_1998,
doi = {10.1088/0953-4075/31/10/002},
url = {https://doi.org/10.1088/0953-4075/31/10/002},
year = {1998},
month = {may},
publisher = {},
volume = {31},
number = {10},
pages = {L447},
author = {Anatoli S Kheifets and Igor Bray},
title = {Application of the CCC method to the calculation of helium double-photoionization triply differential cross sections},
journal = {Journal of Physics B: Atomic, Molecular and Optical Physics}
}

@article{PhysRevA.69.032707,
  title = {Theoretical treatment of double photoionization of helium using a $B$-spline implementation of exterior complex scaling},
  author = {McCurdy, C. W. and Horner, D. A. and Rescigno, T. N. and Mart\'{\i}n, F.},
  journal = {Phys. Rev. A},
  volume = {69},
  issue = {3},
  pages = {032707},
  numpages = {12},
  year = {2004},
  month = {Mar},
  publisher = {American Physical Society},
  doi = {10.1103/PhysRevA.69.032707},
  url = {https://link.aps.org/doi/10.1103/PhysRevA.69.032707}
}

@article{chakrabarti2005comparison,
  title={A comparison of the triple differential cross sections for double photoionization of H-, He and Li+ at low energy},
  author={Chakrabarti, K},
  journal={Journal of Physics B: Atomic, Molecular and Optical Physics},
  volume={38},
  number={14},
  pages={2487--2493},
  year={2005},
  DOI ={10.1088/0953-4075/38/14/012}
}

@article{foster2006charge,
  title={Charge-dependent effects in double photoionization of He-like ions},
  author={Foster, M and Colgan, J},
  journal={Journal of Physics B: Atomic, Molecular and Optical Physics},
  volume={39},
  number={24},
  pages={5067--5078},
  year={2006},
  DOI ={10.1088/0953-4075/39/24/004}
}

@article{J_Colgan_2001,
doi = {10.1088/0953-4075/34/15/101},
url = {https://doi.org/10.1088/0953-4075/34/15/101},
year = {2001},
month = {jul},
publisher = {},
volume = {34},
number = {15},
pages = {L457},
author = {J Colgan and M S Pindzola and F Robicheaux},
title = {Fully quantal (γ, 2e) calculations for
absolute differential cross sections of helium},
journal = {Journal of Physics B: Atomic, Molecular and Optical Physics}
}

@article{PhysRevA.62.065402,
  title = {Equal energy-sharing double photoionization of helium from near-threshold to high energies},
  author = {Kheifets, A. S. and Bray, Igor},
  journal = {Phys. Rev. A},
  volume = {62},
  issue = {6},
  pages = {065402},
  numpages = {4},
  year = {2000},
  month = {Nov},
  publisher = {American Physical Society},
  doi = {10.1103/PhysRevA.62.065402},
  url = {https://link.aps.org/doi/10.1103/PhysRevA.62.065402}
}

@article{PhysRevA.67.064701,
  title = {Kinetic correlation in the final-state wave function in photo-double-ionization of He},
  author = {Otranto, S. and Garibotti, C. R.},
  journal = {Phys. Rev. A},
  volume = {67},
  issue = {6},
  pages = {064701},
  numpages = {4},
  year = {2003},
  month = {Jun},
  publisher = {American Physical Society},
  doi = {10.1103/PhysRevA.67.064701},
  url = {https://link.aps.org/doi/10.1103/PhysRevA.67.064701}
}

@article{PhysRevA.71.034703,
  title = {Charge and energy-dependence of the Gaussian description of the triply differential cross sections for equal-energy sharing photo-double-ionization of two-electrons ions},
  author = {Otranto, S. and Garibotti, C. R.},
  journal = {Phys. Rev. A},
  volume = {71},
  issue = {3},
  pages = {034703},
  numpages = {4},
  year = {2005},
  month = {Mar},
  publisher = {American Physical Society},
  doi = {10.1103/PhysRevA.71.034703},
  url = {https://link.aps.org/doi/10.1103/PhysRevA.71.034703}
}

@article{PhysRevLett.85.530,
  title = {Double Photoionization of Helium Down to 100 meV above Threshold},
  author = {Huetz, A. and Mazeau, J.},
  journal = {Phys. Rev. Lett.},
  volume = {85},
  issue = {3},
  pages = {530--533},
  numpages = {0},
  year = {2000},
  month = {Jul},
  publisher = {American Physical Society},
  doi = {10.1103/PhysRevLett.85.530},
  url = {https://link.aps.org/doi/10.1103/PhysRevLett.85.530}
}

@article{achler2001photo,
  title={Photo double ionization of He by circular and linear polarized single-photon absorption},
  author={Achler, M and Mergel, V and Spielberger, L and D{\"o}rner, R and Azuma, Y and Schmidt-B{\"o}cking, H},
  journal={Journal of Physics B: Atomic, Molecular and Optical Physics},
  volume={34},
  number={6},
  pages={965--981},
  year={2001},
  DOI ={10.1088/0953-4075/34/6/301}
}

@article{dawson2001helium,
  title={Helium ($\gamma$, 2e) triple differential cross sections at an excess energy of 60 eV},
  author={Dawson, C and Cvejanovic, S and Seccombe, DP and Reddish, TJ and Maulbetsch, F and Huetz, A and Mazeau, J and Kheifets, AS},
  journal={Journal of Physics B: Atomic, Molecular and Optical Physics},
  volume={34},
  number={16},
  pages={L525--L533},
  year={2001},
  DOI ={10.1088/0953-4075/34/16/104}
}

@article{PhysRevLett.74.2192,
  title = {Effect of Electron Energy Sharing on the Double Photoionization of Helium Near Threshold},
  author = {Lablanquie, P. and Mazeau, J. and Andric, L. and Selles, P. and Huetz, A.},
  journal = {Phys. Rev. Lett.},
  volume = {74},
  issue = {12},
  pages = {2192--2195},
  numpages = {0},
  year = {1995},
  month = {Mar},
  publisher = {American Physical Society},
  doi = {10.1103/PhysRevLett.74.2192},
  url = {https://link.aps.org/doi/10.1103/PhysRevLett.74.2192}
}

@article{PhysRevA.65.034702,
  title = {Double photoionization of He at 80 eV excess energy in the equal-energy-sharing condition},
  author = {Turri, G. and Avaldi, L. and Bolognesi, P. and Camilloni, R. and Coreno, M. and Berakdar, J. and Kheifets, A. S. and Stefani, G.},
  journal = {Phys. Rev. A},
  volume = {65},
  issue = {3},
  pages = {034702},
  numpages = {4},
  year = {2002},
  month = {Feb},
  publisher = {American Physical Society},
  doi = {10.1103/PhysRevA.65.034702},
  url = {https://link.aps.org/doi/10.1103/PhysRevA.65.034702}
}

@article{PhysRevLett.89.033004,
  title = {Mechanisms of Photo Double Ionization of Helium by 530 eV Photons},
  author = {Knapp, A. and Kheifets, A. and Bray, I. and Weber, Th. and Landers, A. L. and Sch\"ossler, S. and Jahnke, T. and Nickles, J. and Kammer, S. and Jagutzki, O. and Schmidt, L. Ph. H. and Osipov, T. and R\"osch, J. and Prior, M. H. and Schmidt-B\"ocking, H. and Cocke, C. L. and D\"orner, R.},
  journal = {Phys. Rev. Lett.},
  volume = {89},
  issue = {3},
  pages = {033004},
  numpages = {4},
  year = {2002},
  month = {Jun},
  publisher = {American Physical Society},
  doi = {10.1103/PhysRevLett.89.033004},
  url = {https://link.aps.org/doi/10.1103/PhysRevLett.89.033004}
}

@article{brauning1998absolute,
  title={Absolute triple differential cross sections for photo-double ionization of helium-experiment and theory},
  author={Br{\"a}uning, H and D{\"o}rner, R and Cocke, CL and Prior, MH and Kr{\"a}ssig, B and Kheifets, AS and Bray, I and Br{\"a}uning-Demian, A and Carnes, K and Dreuil, S and others},
  journal={Journal of Physics B: Atomic, Molecular and Optical Physics},
  volume={31},
  number={23},
  pages={5149--5160},
  year={1998},
  DOI = {10.1088/0953-4075/31/23/012}
}

@article{PhysRevA.81.063419,
  title = {Double photoionization of excited lithium and beryllium},
  author = {Yip, F. L. and McCurdy, C. W. and Rescigno, T. N.},
  journal = {Phys. Rev. A},
  volume = {81},
  issue = {6},
  pages = {063419},
  numpages = {7},
  year = {2010},
  month = {Jun},
  publisher = {American Physical Society},
  doi = {10.1103/PhysRevA.81.063419},
  url = {https://link.aps.org/doi/10.1103/PhysRevA.81.063419}
}

@article{brauner1989triply,
  title={Triply-differential cross sections for ionisation of hydrogen atoms by electrons and positrons},
  author={Brauner, M and Briggs, JS and Klar, H},
  journal={Journal of Physics B: Atomic, Molecular and Optical Physics},
  volume={22},
  number={14},
  pages={2265--2287},
  year={1989}
}

@article{maulbetsch1993angular,
  title={Angular distribution of electrons following double photoionization},
  author={Maulbetsch, F and Briggs, JS},
  journal={Journal of Physics B: Atomic, Molecular and Optical Physics},
  volume={26},
  number={11},
  pages={1679--1696},
  year={1993},
  DOI = {10.1088/0953-4075/26/11/005}
}

@article{maulbetsch1994double,
  title={Double photoionization in the case of unequal energy sharing},
  author={Maulbetsch, F and Briggs, JS},
  journal={Journal of Physics B: Atomic, Molecular and Optical Physics},
  volume={27},
  number={18},
  pages={4095--4104},
  year={1994},
  DOI= {10.1088/0953-4075/27/18/009}
}

@article{maulbetsch1993angular2,
  title={The angular distribution of equal-energy electrons following double photoionization},
  author={Maulbetsch, F and Briggs, JS},
  journal={Journal of Physics B: Atomic, Molecular and Optical Physics},
  volume={26},
  number={19},
  pages={L647--L652},
  year={1993},
  DOI ={10.1088/0953-4075/26/19/003}
}

@article{PhysRevLett.72.3799,
  title = {Three-body Coulomb continuum problem},
  author = {Berakdar, J. and Briggs, J. S.},
  journal = {Phys. Rev. Lett.},
  volume = {72},
  issue = {24},
  pages = {3799--3802},
  numpages = {0},
  year = {1994},
  month = {Jun},
  publisher = {American Physical Society},
  doi = {10.1103/PhysRevLett.72.3799},
  url = {https://link.aps.org/doi/10.1103/PhysRevLett.72.3799}
}

@article{hda1994angular,
  title={Angular distributions of electrons in the (e, 3 e) reaction},
  author={Hda, H and Dal Cappello, C and Langlois, J},
  journal={Zeitschrift f{\"u}r Physik D Atoms, Molecules and Clusters},
  volume={29},
  number={1},
  pages={25--29},
  year={1994},
  publisher={Springer},
  DOI = {https://doi.org/10.1007/BF01437160}
}

@article{PhysRevA.51.3735,
  title = {Angular distributions in the double ionization of the noble gases by electron impact},
  author = {Dal Cappello, C. and Hda, H. and Roy, A. C.},
  journal = {Phys. Rev. A},
  volume = {51},
  issue = {5},
  pages = {3735--3744},
  numpages = {0},
  year = {1995},
  month = {May},
  publisher = {American Physical Society},
  doi = {10.1103/PhysRevA.51.3735},
  url = {https://link.aps.org/doi/10.1103/PhysRevA.51.3735}
}

@article{le1997accurate,
  title={Accurate analytic wavefunctions for two-electron atoms},
  author={Le Sech, C},
  journal={Journal of Physics B: Atomic, Molecular and Optical Physics},
  volume={30},
  number={2},
  pages={L47--L50},
  year={1997},
  DOI = {10.1088/0953-4075/30/2/003}
}

@article{PhysRevA.56.R2514,
  title = {Effective Sommerfeld parameters in the three-body Coulomb continuum problem},
  author = {Chen, Zhangjin and Shi, Qicun and Zhang, Suimeng and Chen, Ji and Xu, Kezun},
  journal = {Phys. Rev. A},
  volume = {56},
  issue = {4},
  pages = {R2514(R)--R2517(R)},
  numpages = {0},
  year = {1997},
  month = {Oct},
  publisher = {American Physical Society},
  doi = {10.1103/PhysRevA.56.R2514},
  url = {https://link.aps.org/doi/10.1103/PhysRevA.56.R2514}
}

@article{peterkops1977theory,
  title={Theory of ionization of atoms by electron impact},
  author={Peterkops, Raimonds},
  journal={Theory of Ionisation of Atoms by Electron Impact (Colorado Associated University Press, Boulder,
1977)}
}

@article{bello2019role,
  title={Role of initial-state electron correlation in one-photon double ionization of atoms and molecules},
  author={Bello, Roger Y and Yip, Frank L and Rescigno, Thomas N and Lucchese, Robert R and McCurdy, C William},
  journal={Physical Review A},
  volume={99},
  number={1},
  pages={013403},
  year={2019},
  publisher={APS},
  DOI = {https://doi.org/10.1103/PhysRevA.99.013403 }
}

@article{mansouri2004double,
  title={Double ionization of H2 by electron impact: a second Born treatment},
  author={Mansouri, A and Dal Cappello, C and Houamer, S and Charpentier, I and Lahmam-Bennani, A},
  journal={Journal of Physics B: Atomic, Molecular and Optical Physics},
  volume={37},
  number={6},
  pages={1203--1214},
  year={2004},
  DOI = {10.1088/0953-4075/37/6/006}
}

@article{lamy2016second,
  title={The second Born approximation for the double ionization of N2 by electron impact},
  author={Lamy, P and Cappello, C Dal and Charpentier, Isabelle and Ruiz-Lopez, MF and Hervieux, Paul-Antoine},
  journal={Journal of Physics B: Atomic, Molecular and Optical Physics},
  volume={49},
  number={13},
  pages={135203},
  year={2016},
  publisher={IOP Publishing},
  DOI = {10.1088/0953-4075/49/13/135203}
}

@article{dal2011second,
  title={The second Born approximation for the single and double ionization of atoms by electrons and positrons},
  author={Dal Cappello, C and Haddadou, A and Menas, F and Roy, AC},
  journal={Journal of Physics B: Atomic, Molecular and Optical Physics},
  volume={44},
  number={1},
  pages={015204},
  year={2011},
  DOI = {10.1088/0953-4075/44/1/015204}
}

@article{chuluunbaatar2012correlated,
  title={The correlated two-centre double continuum and the double ionization of H2 and N2 by fast electron impact},
  author={Chuluunbaatar, O and Gusev, AA and Joulakian, BB},
  journal={Journal of Physics B: Atomic, Molecular and Optical Physics},
  volume={45},
  number={1},
  pages={015205},
  year={2012},
  DOI = {10.1088/0953-4075/45/1/015205}
}

@article{dhankhar2020double,
  title={Double ionization of helium by twisted electron beam},
  author={Dhankhar, Nikita and Mandal, Aditi and Choubisa, R},
  journal={Journal of Physics B: Atomic, Molecular and Optical Physics},
  volume={53},
  number={15},
  pages={155203},
  year={2020},
  publisher={IOP Publishing},
  DOI = {10.1088/1361-6455/ab8718}
}

@article{maulbetsch1995selection,
  title={Selection rules for transitions to two-electron continuum states},
  author={Maulbetsch, Fritz and Briggs, JS},
  journal={Journal of Physics B: Atomic, Molecular and Optical Physics},
  volume={28},
  number={4},
  pages={551--564},
  year={1995},
  DOI = {10.1088/0953-4075/28/4/007}
}

@article{cvejanovic2000photodouble,
  title={Photodouble ionization of helium at an excess energy of 40 eV},
  author={Cvejanovic, S and Wightman, JP and Reddish, TJ and Maulbetsch, F and MacDonald, MA and Kheifets, AS and Bray, Igor},
  journal={Journal of Physics B: Atomic, Molecular and Optical Physics},
  volume={33},
  number={2},
  pages={265--283},
  year={2000},
  DOI = {10.1088/0953-4075/33/2/311}
}

@article{lucey1998gauge,
  title={Gauge discrepancies in calculations of on helium},
  author={Lucey, SP and Rasch, J and Whelan, Colm T and Walters, HRJ},
  journal={Journal of Physics B: Atomic, Molecular and Optical Physics},
  volume={31},
  number={6},
  pages={1237--1258},
  year={1998},
  DOI = {10.1088/0953-4075/31/6/011}
}

@article{kornberg1999electron,
  title={Electron angular distributions in double photoionization: Use of effective Sommerfeld parameters},
  author={Kornberg, MA and Rodriguez, VD},
  journal={The European Physical Journal D-Atomic, Molecular, Optical and Plasma Physics},
  volume={5},
  number={2},
  pages={221--224},
  year={1999},
  publisher={Springer},
  DOI = {https://doi.org/10.1007/s100530050248}
}

@article{banyard1969analysis,
  title={Analysis of Electron Correlation in Two-Electron Systems. I. H-, He, and Li+},
  author={Banyard, KE and Baker, CC},
  journal={The Journal of Chemical Physics},
  volume={51},
  number={6},
  pages={2680--2689},
  year={1969},
  publisher={American Institute of Physics},
  DOI = {https://doi.org/10.1063/1.1672394}
}

@article{choubisa2003coplanar,
  title={Coplanar (e, 3 e) differential cross-section of He atom},
  author={Choubisa, R and Bhullar, AS and Sud, KK},
  journal={Pramana},
  volume={60},
  number={6},
  pages={1187--1201},
  year={2003},
  publisher={Springer},
  DOI = {https://doi.org/10.1007/BF02704286}
}

@book{bransden2003physics,
  author    = {Bransden, B. H. and Joachain, C. J.},
  title     = {Physics of Atoms and Molecules},
  publisher = {Prentice Hall},
  year      = {2003},
  isbn      = {9780582356924}
}

@article{PhysRevA.45.8185,
  title = {Orbital angular momentum of light and the transformation of Laguerre-Gaussian laser modes},
  author = {Allen, L. and Beijersbergen, M. W. and Spreeuw, R. J. C. and Woerdman, J. P.},
  journal = {Phys. Rev. A},
  volume = {45},
  issue = {11},
  pages = {8185--8189},
  numpages = {0},
  year = {1992},
  month = {Jun},
  publisher = {American Physical Society},
  doi = {10.1103/PhysRevA.45.8185},
  url = {https://link.aps.org/doi/10.1103/PhysRevA.45.8185}
}
\end{document}